\documentclass[prx,amssymb,superscriptaddress, twocolumn]{revtex4-2}
\usepackage{amsmath}
\usepackage{amssymb}
\usepackage{graphicx}
\usepackage{ulem}
\usepackage[toc,page]{appendix}
\usepackage{mathtools}
\usepackage{mathrsfs}

\newcommand{\be}{\begin{equation}}
\newcommand{\ee}{\end{equation}}

\newcommand{\ra}{\rangle}
\newcommand{\la}{\langle}

\newcommand{\bea}{\begin{eqnarray}}
\newcommand{\eea}{\end{eqnarray}}

\newcommand{\nn}{\nonumber}

\usepackage[colorlinks=true,linkcolor=blue,citecolor=blue,filecolor=blue,urlcolor=blue,pdfstartview=FitH,breaklinks=true]{hyperref}
\usepackage{xcolor}
\usepackage{color}

\begin{document}

\title{The quantum memory of a delayed beam splitter
}

\author{Laura Pilozzi}
\email{laura.pilozzi@cnr.it}
\affiliation{Institute for Complex Systems, National Research Council (ISC-CNR), Via dei Taurini 19, 00185 Rome, Italy}%
\author{Carlo Danieli}
\affiliation{Institute for Complex Systems, National Research Council (ISC-CNR), Via dei Taurini 19, 00185 Rome, Italy}%
\author{Claudio Conti}
\affiliation{Department of Physics, Sapienza University, 00185 Rome, Italy}


\begin{abstract}

Delayed coherent interactions constitute a powerful resource for engineering the dynamical and quantum properties of photonic systems without resorting to measurement-based feedback. In this work, we develop a theoretical framework for a passive beam splitter embedded in a coherent feedback loop with a finite propagation delay. Starting from the recursive input-output relations, we derive an exact analytical solution in both the time and frequency domains, and obtain the effective transfer function that governs the spectral response of the network. The delayed feedback naturally gives rise to frequency-selective interferences, phase-dependent transmission, and non-Markovian dynamics, paving the way to exploit memory effects for quantum control tasks.
Particular attention is devoted to delay-induced hysteresis-like behavior under periodic coherent excitation and the spectral modification of quadrature squeezing induced by the coherent feedback.

\end{abstract}

\maketitle
\section{Introduction}
The controlled manipulation of quantum light constitutes one of the fundamental challenges of modern quantum optics and information science~\cite{RevModPhys.84.621}. In this context, passive linear optical devices prove to be instrumental components of both free-space and integrated photonic platforms, due to their ability to coherently manipulate optical fields.
Beam splitters, phase shifters, and interferometers are, indeed, among the elementary building blocks of a broad range of quantum technologies~\cite{Acin2018,Wang2020}, including communication~\cite{Gisin2007,RevModPhys.74.145}, sensing~\cite{RevModPhys.89.035002} and photonic computing~\cite{Ladd2010}.
When equipped with a \textit{coherent feedback} mechanism~\cite{PhysRevA.62.022108}, they can be valuable elements in optical networks~\cite{Gough2009}, enabling enhanced control and dynamic manipulation of optical signals.

Unlike \textit{measurement-based feedbacks}~\cite{Wiseman_Milburn_2009}, in which the optical field is measured and the resulting classical information is fed back to the system, coherent feedback relies exclusively through the direct interaction between optical fields. As a consequence, no measurement-induced back action is introduced, allowing quantum coherence and correlations to be preserved throughout the evolution.
This is an essential issue, for example, in quantum error correction techniques \cite{PhysRevA.52.R2493,PhysRevA.54.1098} and entanglement purification \cite{PhysRevLett.76.722} protocols.

Among the various forms of coherent control, \textit{delayed} coherent feedbacks play a particularly important role. The finite propagation time, required by light to travel through the feedback path, introduces memory into the system, making its evolution intrinsically non-Markovian~\cite{Liu2011}.

In this work, we demonstrate how introducing finite-delay coherent feedback induces non-Markovian dynamics in one of the simplest and most fundamental optical components, namely the \textit{beam splitter}. 
Although a conventional beam splitter is usually regarded as an static device, its embedding in a coherent feedback loop transforms it into a dynamical one. 
Here we show how this simple setup exhibits a rich phenomenology, including frequency-selective interferences, oscillatory transmission spectra, and, more interesting, modifications of quantum fluctuations. 

Starting from the recursive input-output equations, by exact analytical solutions in both the time and frequency domains, we obtain an effective transfer function governing the optical response of a feedback-driven quantum beam splitter.
We demonstrate that, under a periodic excitation, hysteresis input-output cycles arise due to the propagation delay. 
In this temporal nonlocal behaviour, memory is not induced by a time-dependent internal variable of the system, as {\it e.g.} in memristors~\cite{1083337,Spagnolo2022,Solano}, but is encoded in the propagating optical field. This feature may enable quantum-state reconstruction~\cite{WELSCH199963}.
The role of quantum correlations in shaping the squeezing spectrum~\cite{Drummond} is also examined. It is shown that, the frequency dependence of the transfer function allows to rotate the input squeezing axis and selectively modify quantum fluctuations.

While the general input-output relations are valid for arbitrary quantum states, we focus our analysis on Gaussian states.
We study quantum state features, arising from feedback loop iterations, in the phase space representation. 
Despite the coherent feedback, the transformation remains linear and therefore preserves the Gaussian character of input states.
This paves the way for exploiting machine-learning techniques for the design of delayed coherent-feedback networks~\cite{PhysRevA.106.013518}. The experimentally accessible parameters of the system, including the beam splitter reflectivity, propagation delay, optical phase, attenuation, and even the topology of multiple interconnected feedback loops, define a high-dimensional optimization landscape. Neural-network architectures based on the pullback representation of Gaussian transformations~\cite{PhysRevA.106.013518} may provide an efficient framework for exploring this space and identifying configurations that optimize selected quantum performance metrics.

The theoretical model is then connected with realistic photonic implementations based on fiber directional couplers. In this context, the phenomenological beam splitter coefficients are related to physically measurable quantities such as the coupling coefficient, coupling length, propagation delay, and optical losses, providing a direct link between the theoretical description and experimentally accessible systems.

\section{Quantum beam splitters with feedback}

\begin{figure}[h]
	\includegraphics[width=1\columnwidth]{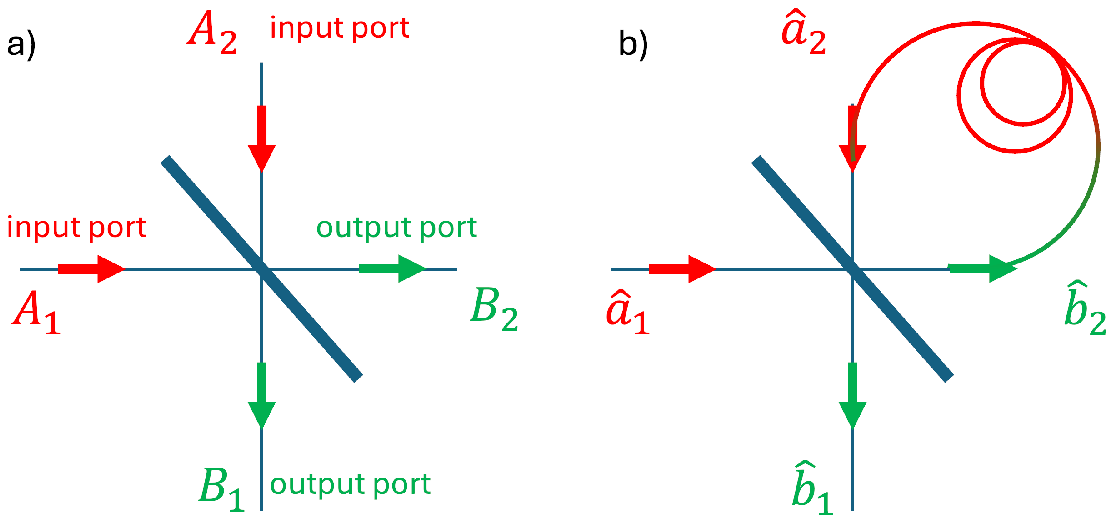} 
	\caption{Schematic arrangement of a beam splitter: a) photons that come in the input ports $A_i$ get partially transmitted and partially reflected in the output ports $B_i$. b) A quantum beam splitter with feedback where the output port $b_2$ is fed back into the input port $a_2$. }
	\label{fig:bs}
\end{figure}

Let's first recall that a quantum beam splitter is just a classical beam splitter operating at the level of individual photons. 
As linear lossless optical devices both mix two input modes, in port $A_i(a_i)$, into two output modes in port $B_i(b_i)$, as schematically shown in Fig.~\ref{fig:bs}.

In the classical picture, the input complex field amplitudes $E_{A_1}$ and $E_{A_2}$ are related to the output amplitudes $E_{B_1}$ and $E_{B_2}$ via a unitary transformation:
\begin{equation}
\begin{pmatrix}
E_{B_1} \\
E_{B_2}
\end{pmatrix}
=
\begin{pmatrix}
e^{i\phi_r}\cos\theta  & e^{i\phi_t}\sin\theta \\
-e^{-i\phi_t}\sin\theta & e^{-i\phi_r}\cos\theta
\end{pmatrix}
\begin{pmatrix}
E_{A_1} \\
E_{A_2}
\end{pmatrix},
\end{equation}

In quantum optics, the same transformation applies to the annihilation operators $\hat{a}_1$ and $\hat{a}_2$ associated with the input modes to produce the output operators $\hat{b}_1$ and $\hat{b}_2$:
\begin{equation}
\begin{pmatrix}
\hat{b}_1 \\
\hat{b}_2
\end{pmatrix}
=
\begin{pmatrix}
\cos\theta  & e^{i\phi}\sin\theta \\
-e^{-i\phi}\sin\theta & \cos\theta
\end{pmatrix}
\begin{pmatrix}
\hat{a}_1 \\
\hat{a}_2
\end{pmatrix}
\label{eq:trasf}
\end{equation}
\\
with unitary constraints ensuring preservation of the bosonic commutation relations, 
$[ \hat{x}_i,\hat{x}_j^{\dag} ]=\delta_{ij}$, with $\hat{x}=\hat{a},\hat{b}$ and $\hat{x}^{\dag}$ the photon creation operator.

The unitary operator $\hat{U}_{\mathrm{BS}}$ generating the linear mode mixing in Eq.~(\ref{eq:trasf}) is: 
\begin{equation}
\hat{U}_{\mathrm{BS}}(\theta,\phi)=\exp\!\left[ \theta \left( e^{i\phi}\,\hat{a}_1^\dagger \hat{a}_2 - e^{-i\phi}\,\hat{a}_2^\dagger \hat{a}_1 \right) \right]
\label{eq:UBS}
\end{equation}
where $\phi=\phi_t-\phi_r$  encodes the relative phase between reflection ($\cos^2(\theta)$) and transmission ($\sin^2(\theta)$) amplitudes.
A formal derivation is provided in Appendix~\ref{App BS} where a phase-space description is also given.

\subsection{Recursive dynamics}

A particularly interesting situation for a quantum beam splitter emerges when one of the output ports is coherently fed back into one of the input ports. 
Suppose that output mode $\hat b_2$ is re-injected into the second input $\hat a_2$, after propagation through a feedback loop characterized by a trasmission coefficient $\eta \in [0,1]$, phase shift $\alpha$, and delay time $\tau$. 
The feedback condition can then be written as
\begin{equation}
\hat a_2(t)
=
\sqrt{\eta}\,e^{i\alpha}\,
\hat b_2(t-\tau)
+
\sqrt{1-\eta}\,\hat v(t-\tau_v)
\label{eq:deli}
\end{equation}
where $\hat v(t)$ is an environmental vacuum operator introduced to preserve the bosonic commutation relations, as shown in Appendix~\ref{App loss}.
The parameter $\tau_v \in [0,\tau]$ locates the vacuum injection somewhere along the propagation channel.
This is a reasonable approximation of the exact description for loss distribution of a delay line that would result in:
\begin{equation}
\hat a_2(t)
=
\sqrt{\eta}\,e^{i\alpha}\,
\hat b_2(t-\tau)
+
\int_{0}^{\tau}K(s)\hat v(t-s)ds
\end{equation}
where $K(s)$ is the kernel of the distribution.
When the the distributed vacuum is replaced by a single instantaneous delayed one, the parameter $\tau_v$ has a clear physical interpretation: with
$\tau_v=0$ all losses are concentrated at the end of the delay line (the usual lumped-loss model); with 
$0<\tau_v<\tau$ the effective vacuum is located along the propagation path; with 
$\tau_v=\tau$ the vacuum enters at the beginning of the delay line and experiences the full propagation time.

Substituting the beam splitter relations, Eq.~(\ref{eq:trasf}), into the feedback condition, Eq.~(\ref{eq:deli}), generates a recursive evolution equation.
Indeed, given:
\begin{equation}
\hat b_2(t-\tau)
=-e^{-i\phi}\sin\theta \, \hat a_1(t-\tau)
+
\cos\theta \, \hat a_2(t-\tau)
\end{equation}
we have: 
\begin{equation}
\hat a_2(t) = x\,\hat a_1(t-\tau) + y\,\hat a_2(t-\tau) + z\,\hat v(t-\tau_v)
\label{eq:sint}
\end{equation}
with $x=-\sqrt{\eta}e^{i(\alpha-\phi)}\sin\theta$, $y=\sqrt{\eta}e^{i\alpha}\cos\theta$ and $z=\sqrt{1-\eta}$. This, explicitly, shows that the input mode $\hat a_2(t)$ depends on its own past value $\hat a_2(t-\tau)$ and that past states affect future dynamics. 

After $n$ feedback loops -- {\it i.e.} $n$ recursive substitutions -- $t\in[n\tau,(n+1)\tau[$, thus we get
\begin{align}
\hat a_2(t) &=
x\sum_{k=1}^{n} y^{k-1}
\hat a_1\!\left(t-k\tau\right)
+
y^{n} \hat a_2\!\left(t-n\tau\right)\nn \\
&+
z\sum_{k=1}^{n-1} y^k
\hat v\!\left(t-k\tau_v\right)
\label{eq:8}
\end{align}
Physically, this expansion represents all possible round trips of the field inside the feedback loop: the first term of the sum corresponds to completing one loop, the second term corresponds to completing two loops, and higher-order terms to multiple delayed self-interference processes.
Let us observe that in the time-interval $[n\tau,(n+1)\tau[$, $t-n\tau \in[0,\tau[$, thus $\hat a_2\!\left(t-n\tau\right)=0$. This is because within $[0,\tau[$ the feedback loop has not been completed. Therefore, Eq.~\eqref{eq:8} for $t\in[n\tau,(n+1)\tau[$ reduces to
\begin{equation}
\hat a_2(t)
=
x\sum_{k=1}^{n} y^{k-1}
\hat a_1\!\left(t-k\tau\right)
+
z\sum_{k=1}^{n} y^k
\hat v\!\left(t-k\tau_v\right)
\label{eq:steady}
\end{equation}
The system therefore behaves analogously to a quantum optical cavity and its description can be done in both frequency and time domain~\cite{Vahala2003}. 
Among these two, the frequency-domain representation is particularly convenient for stationary inputs and for the calculation of transfer functions, spectra, and squeezing spectra. By contrast, the time-domain representation is better suited for the study of memory effects, delayed dynamics, and hysteresis-like phenomena induced by the feedback loop.

In the frequency domain, applying the Fourier transform,
$\hat a(\omega)
=
\int_{-\infty}^{+\infty}
\hat a(t) e^{i\omega t}dt$, 
to Eq.~(\ref{eq:sint}) 
we obtain 
\begin{equation}
\hat a_2(\omega)
=
x e^{i\omega\tau}\hat a_1(\omega)
+
y e^{i\omega\tau}\hat a_2(\omega)
+
z e^{i\omega\tau_v}\,\hat v(\omega)
\label{eq:xyz}
\end{equation}
Therefore, the feedback mode is:
\begin{equation}
\hat a_2(\omega)
=
\frac{
	x e^{i\omega\tau}
}{
	1-y e^{i\omega\tau}
}\hat a_1(\omega)+\frac{
	z e^{i\omega\tau_v}
}{
1-y e^{i\omega\tau}
}\,\hat v(\omega)
\label{eq:aom}
\end{equation}
The denominator $1-y e^{i\omega\tau}$ contains the complete effect of the feedback loop and can be interpreted as the sum of infinitely many round trips. Whenever
$y e^{i\omega\tau}\approx 1$ resonances occur leading to an enhancement of the circulating field analogous to that observed in optical cavities and ring resonators.
The feedback loop thus acts as a frequency-dependent linear filter.

Equation (\ref{eq:aom}) shows that the system dynamics is driven by the input field entering port \(\hat{a}_1\).
Different input states probe different physical aspects of the system, ranging from transmission probabilities for single photon states to interference effects for coherent states \cite{Glauber} and quantum-noise manipulation and correlation dynamics for squeezed states\cite{Drummond}.

We will rely on the assumption of a Gaussian input only for the computation of squeezing spectra and quadrature variances because for Gaussian states all the information is contained in the quantities $\langle a_i \rangle,\langle a_i^\dagger a_i \rangle,\langle a_i a_i\rangle$ for $i=1,2$ where $\langle \cdot \rangle$ is the expectation value ({\it i.e.} the statistical average over repeated measurements).

\subsection{Expectation value of the output photon number}  
Let us consider the photon number operator associated with the output port $\hat b_1$:
\begin{equation}
\hat n_{b_1}(t)
=
\hat b_1^\dagger(t)\hat b_1(t)
\end{equation}
where, for a symmetric beam splitter ($\theta=\frac{\pi}{4}$) and $\phi=\frac{\pi}{2}$:
\begin{equation}
\hat b_1(t)
=
\frac{\hat a_1(t)+i\hat a_2(t)}{\sqrt{2}} \qquad \hat b_1^\dagger(t)
=
\frac{\hat a_1^\dagger(t)-i\hat a_2^\dagger(t)}{\sqrt{2}} 
\label{eq:bsr}
\end{equation}
These yield 
\begin{align}
	\langle \hat n_{b_1}(t)\rangle
	=
	\frac{1}{2}
[\langle \hat a_1^\dagger(t)\hat a_1(t)\rangle
	+
	\langle \hat a_2^\dagger(t)\hat a_2(t)\rangle\nn \\
	-
	i\,\langle \hat a_2^\dagger(t)\hat a_1(t)\rangle
	+
	i\,\langle \hat a_1^\dagger(t)\hat a_2(t)\rangle
	].
\end{align}
The first two terms describe the photon populations entering the two input ports, while the last two account for their quantum interference. 
These two terms and the delay dependence in Eq.~(\ref{eq:steady}) show the connection with the Hong–Ou–Mandel effect, in which two indistinguishable photons interfere at a beam splitter, suppressing coincidence counts at zero relative delay and producing the characteristic dip \cite{Hong1987HOM}.

Let us consider the interesting case of a monochromatic input field:
$\hat a_1(t)=\hat a_1\,e^{-i\omega_0 t}$
with $\hat a_1$ time-independent. Its Fourier transform is \(\hat a_1(\omega)=\delta(\omega-\omega_0)\hat a_1\).

Eq.~(\ref{eq:aom}) and the beam-splitter relations in Eq.~(\ref{eq:bsr}) then yield
\begin{equation}
\hat b_1(\omega)
=
S_{\rm eff}(\omega)
\hat a_1(\omega)+N_{\rm eff}(\omega)
\hat v(\omega)
\label{eq:b1}
\end{equation}
where
\begin{align}
&S_{\rm eff}(\omega)
=
\frac{1}{\sqrt{2}}
\left(
1+
\frac{ix e^{i\omega\tau}}
{1-y e^{i\omega\tau}}
\right)\nn \\
&N_{\rm eff}(\omega)
=
\frac{1}{\sqrt{2}}
\frac{i z e^{i\omega\tau_v}}
{1-y e^{i\omega\tau}}
\label{eq:seff}
\end{align}
are the effective transfer functions. Note that, for a stationary vacuum the delay time $\tau_v$ has no influence since $\la \hat{v}^\dagger(\omega)  \hat{v}(\omega) \ra=0$. 
The output intensity is therefore:
\begin{equation}
\langle \hat n_{b_1}(\omega)\rangle = |S_{\rm eff}(\omega)|^2 \langle \hat n_{a_1}\rangle 
\label{eq:seff2}
\end{equation}

\begin{figure}[h]
	\includegraphics[width=1\columnwidth]{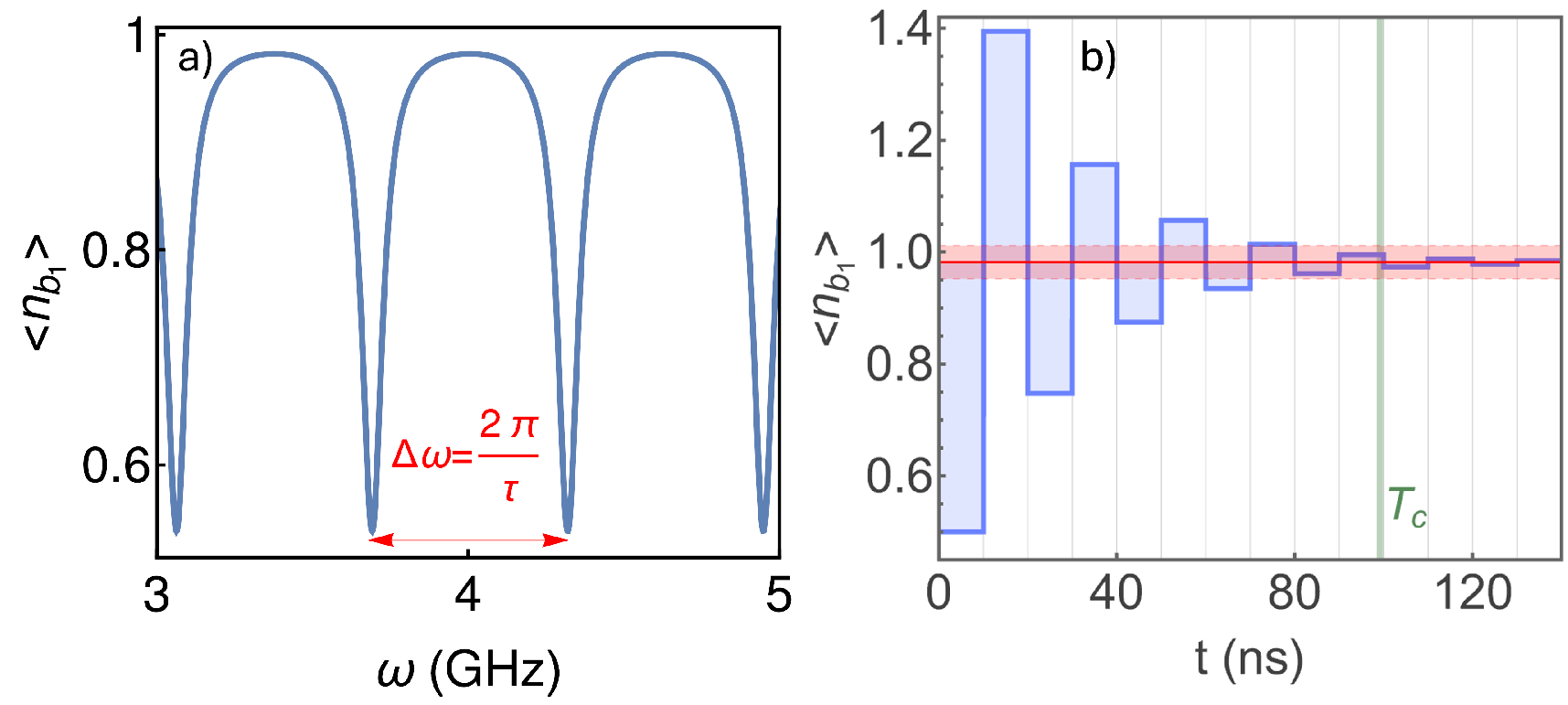}  
	\caption{Mean output photon number as a function of frequency (a) and time (b), for a coherent state input $\hat a_1|\beta\ra=\beta|\beta\ra$ with $\beta=1$ and a feedback line with $\tau$=10 ns, $\eta=0.9, \alpha=\frac{\pi}{4}$. The minima in a) as well as the oscillations in b) are one of the most characteristic signatures of coherent feedback. They arise from destructive interference between the field that exits the beam splitter directly and the field that has circulated through the feedback loop. The damped transient oscillations in b) are associated with successive feedback contributions.}
	\label{fig:freq}
\end{figure}

An example of a frequency-dependent transmission and resonances in the output intensity is given in Fig.~\ref{fig:freq} where the mean output photon number is shown as a function of frequency (a) and time (b), for a feedback line with $\tau$=10 ns, $\eta=0.9, \alpha=\frac{\pi}{4}$. The input is a monochromatic coherent state $\hat a_1|\beta\ra=\beta|\beta\ra$ with $\beta=1$.

In this case, the mean input photon number is $\la n_{a_1}\ra=|\beta|^2$ and the mean output photon number is $\la n_{b_1}(\omega)\ra=|S_{\rm eff}(\omega)|^2|\beta|^2$.
Thus, the output intensity is simply the input intensity modified by the effective transfer function $S_{\rm eff}(\omega)$ of the feedback network.

From Eq.~(\ref{eq:seff}), $S_{\rm eff}(\omega)$  shows that the output is the sum of two contributions: the direct path, the first term, and the feedback path, the second term, proportional to the delayed field that has traversed the loop one or more times.
The factor $e^{i\omega\tau}$ introduces a frequency-dependent phase shift $\omega\tau$. 
Given $x=\frac{i}{\sqrt{2}} \sqrt{\eta}e^{i\alpha}$, for frequency values $\omega^*$ such that $\omega^* \tau+\alpha=2m \pi$ for given $\alpha$ and $\tau$, the direct and delayed fields destructively interfere 
and the output intensity exhibits a minimum  $\la n_{b_1}(\omega^*)\ra = \left| \frac{1-\sqrt{2\eta}}{{\sqrt{2}-\sqrt{\eta}}}\right|^2$.
Moreover, since $e^{-i(\omega+2\pi/\tau)\tau}=e^{-i\omega\tau}$ the transfer function is periodic in angular frequency with period $\Delta\omega=\frac{2\pi}{\tau}$.  
\\
Analogously, the time-domain response of the network, shown in Fig.~\ref{fig:freq}(b) for an input angular frequency \(\omega_o\)=4 GHz, is determined by the analytic structure of the effective transfer function $S_{\rm eff}(\omega)$. Following the onset of the coherent input, the output exhibits oscillations and approach a stationary regime in time.
Convergence is considered to be achieved when the relative error between $S_{\rm eff}(\omega)$ with the infinite series $\frac{1}{1-y e^{i\omega\tau}}$ and its approximation with the finite truncated series falls below a prescribed threshold, $p_{th}$, thereby determining the corresponding number of cycles $N_c$ and convergence time $T_c=N_c \tau$. According to this criterion:
\(N_c=\frac{log(p_{th})-log|1+e^{i \omega_0 \tau}(i x-y) |}{log(|y|}-1\)
and the asymptotic value of the mean output photon number is $\langle \hat n_{b_1}\rangle_s = |S_{\rm eff}(\omega_0)|^2 \langle \hat n_{a_1}\rangle$. It is shown in Fig.~\ref{fig:freq}(b) by the red line while the red shaded region surrounding it represents the interval \([\langle \hat n_{b_1}\rangle_s -p_{th},\langle \hat n_{b_1}\rangle_s +p_{th}]\).
 
\section{Non-Markovian dynamics: hysteresis loops}  
Let us now consider a monochromatic input with a periodically modulated  amplitude, $\hat{a}_1(t)=\sqrt{1+\beta_d \sin \ (\omega_d t)}e^{-i\omega_0 t}f(t)\hat{a}_1$, where the function $f(t)$ describes how the input is switched on. 
The temporal profile of the input field has a significant impact on the structure of these curves. 
Indeed, the finite delay $\tau$ prevents the output from responding instantaneously to the feedback. As a result, during the increasing and decreasing portions of the modulation cycle the system follows different trajectories in the plane
$(\langle \hat n_{\rm a_1}(t)\rangle,\langle \hat n_{\rm b_1}(t)\rangle)$ thus producing hysteresis curves.

\begin{figure*}[t]
	\includegraphics[width=2\columnwidth]{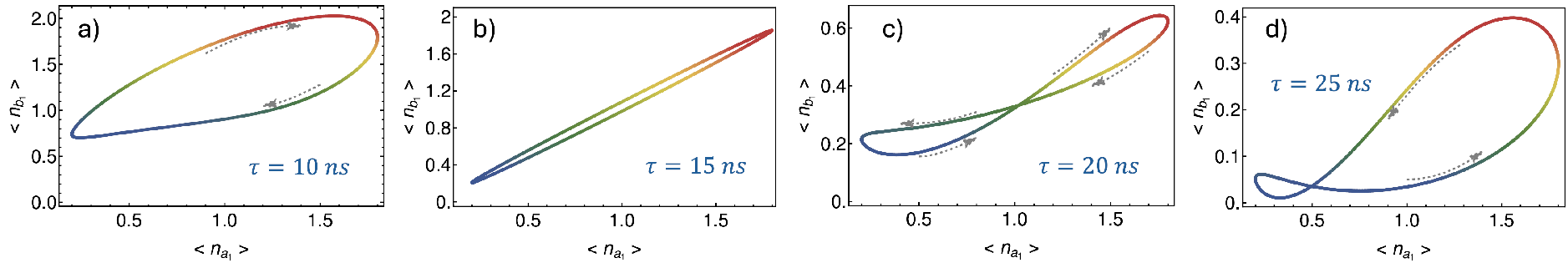}
	\caption{Dynamics of a delayed feedback quantum beam splitter with $\eta=0.9$ and $\alpha=\frac{\pi}{4}$ for different delay lines. Mean output photon number as a function of mean input photon number. The input
		is a periodically modulated excitation $a_1(t)=\sqrt{1+\beta_d \sin \ (\omega_d t)}e^{-i\omega_0 t}$ with $\beta_d=0.8, \, \omega_0=4 \, GHz$, $\omega_d=4.2 \, GHz$ and a) $\tau=10 \, ns$ b) $\tau=15 \, ns$ c) $\tau=20 \, ns$ d) $\tau=25 \, ns$.}
	\label{fig:hyster}
\end{figure*}

If the input field is switched on smoothly, the delayed contributions in Eq.~(\ref{eq:steady}) build up continuously. The output field consequently evolves continuously across the successive feedback cycles, resulting in a continuous trajectory in the input-output plane.
In contrast, for an abruptly switched-on continuous-wave input,  $f(t)=\Theta(t)$ is an Heaviside function. Consequently, each term in Eq.~(\ref{eq:steady}) starts contributing at a different time, given by $\Theta(t-k\tau)$.
The resulting parametric trajectory $(\langle \hat n_{\rm a_1}(t)\rangle,\langle \hat n_{\rm b_1}(t)\rangle)$ is an hysteresis curve over each time range $t\in[n\tau,(n+1)\tau]$. 
As $n$ diverges ({\it i.e.} time $t$ diverges) the hysteresis curves approaches a stationary loop. 
In Fig.~\ref{fig:hyster}), we show four cycles for $n=1$ obtained with different delay times $\tau$. 

The hysteresis closed loop result from the interference between the directly injected field and the delayed feedback contributions. 
Their geometry is governed by the interplay between the delay time \(\tau\), the carrier frequency \(\omega_0\), and the modulation frequency \(\omega_d\). These parameters define two phases \(\phi_0=\omega_0\tau\)  and \(\phi_d=\omega_d\tau\). 
The phase \(\phi_0\) determines the interference conditions between the direct and delayed fields,
influencing the output intensity through constructive
or destructive interference. The phase \(\phi_d\) governs the temporal mismatch between the present and delayed modulation. 
For slow modulation, the delayed field experiences an input intensity similar to the current one, whereas faster modulation produces a larger difference between present and delayed fields, potentially leading to more pronounced and complex hysteresis curves.
The loops may exhibit crossing points at a prescribed input intensity, reminiscent of memristors pinched configurations \cite{Chua_2014} where the device behaves regardless of the dynamical delay.

\begin{figure}[t]
	\includegraphics[width=0.8\columnwidth]{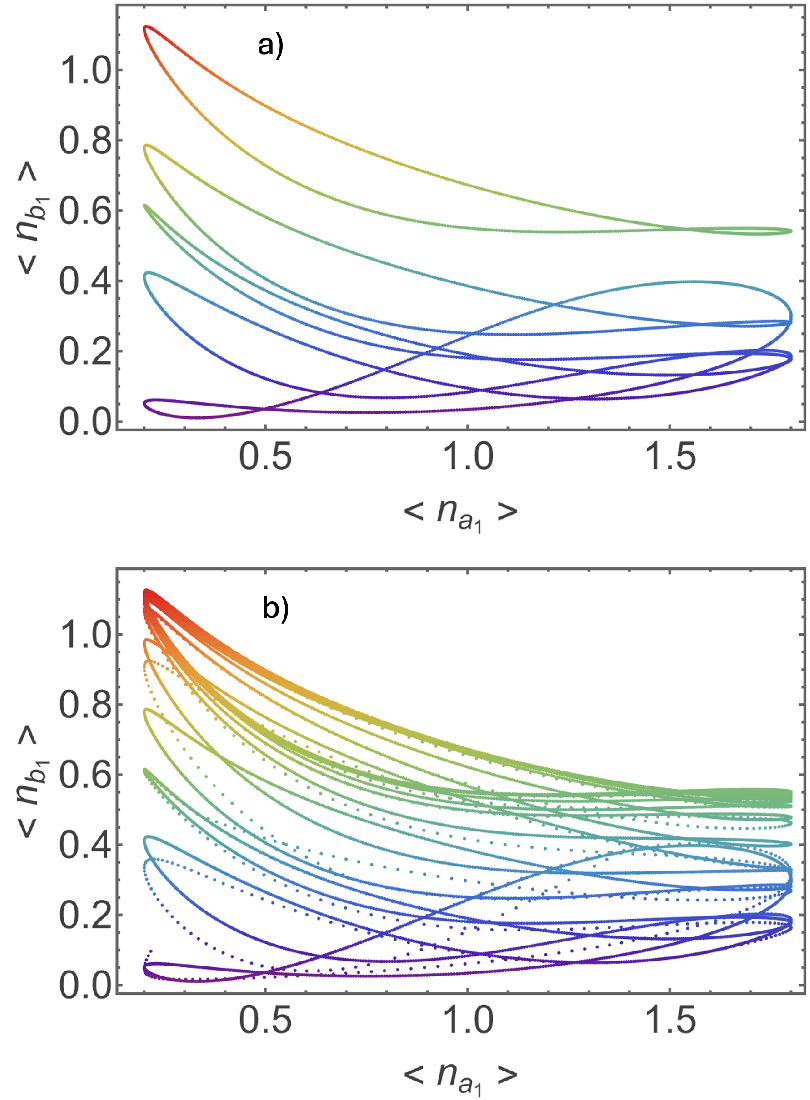}
 \caption{Dynamics of a delayed feedback quantum beam splitter with $\eta=0.9$, $\alpha=\frac{\pi}{4}$ and $\tau=25 \, ns$ for different input conditions. In a) $f(t)=\Theta(t)$; in b)$f(t)=1-e^{-t/T}$ with $T=0.26$ ns.} 
 \label{fig:loops}
 \end{figure}

Fig.~\ref{fig:loops}) shows the hysteresis curves over several feedback cycles for (a) an abruptly input switching-on with $f(t)=\Theta(t)$ and (b) a smooth switching with $f(t)=1-e^{-t/T}$ for $T=0.26$ ns. 
Let us observe that in (a), the bottom loops are obtained for $n=1,2,3$ and $4$, while the top one is the loop for $n=25$ (very close to the stationary loop).

The appearance of closed hysteresis curves for the output photon number as a function of the input one, under a periodically modulated excitation is a remarkable feature of the beam splitter with coherent delayed feedback.  Although the underlying dynamic is linear, the presence of the time delay introduces a memory effect that causes the output to depend not only on the instantaneous input but also on its past history. The output field thus inherits a temporal nonlocality. 

\section{Quadrature variances control: squeezed input states} 
Consider now the case in which the input field at port $a_1$ is prepared in a single-mode squeezed vacuum state,
$|\psi_{\rm in}\rangle
=
\hat S(\zeta)|0\rangle
$,
where $\hat S(\zeta)=\rm exp[\frac{1}{2}(\zeta^*\hat a_1^2-\zeta \hat a_1^{\dagger 2})]$ is the squeezing operator, $\zeta = r e^{i\theta_s}$, $r$ the squeezing parameter and $\theta_s$ the squeezing angle.
\\
This state has vanishing expectation values $\langle \hat a_1\rangle =\langle \hat a_1^\dagger\rangle=0$.
Consequently, the mean value of the input quadratures (see Eq.~(\ref{eq:quad}))
is identically zero  $\langle \hat q_{\rm in}(t)\rangle=\langle \hat p_{\rm in}(t)\rangle=0$ as is for the output ones.
The relevant quantities are instead the second-order moments: 
\begin{align}
\langle
&\hat a_1^{\dagger}\hat a_1
\rangle
=
\sinh^{2}r\equiv N_s
&
\langle
\hat a_1\hat a_1^{\dagger}
\rangle
&=
 1+N_s\nn
\\
\langle
&\hat a_1\hat a_1
\rangle
=
-\frac{e^{i\theta_s}}{2}
\sinh(2r)\equiv M_s
&
\langle
\hat a_1^{\dagger}\hat a_1^{\dagger}
\rangle
&= M_s^*\nn
\end{align}
Here, $N_s$ measures the average photon population while $M_s$ measures the phase-sensitive pair coherence and determines how quantum fluctuations are redistributed among quadratures.
\\
They, completely, characterize a Gaussian squeezed vacuum state and allow to compute output photon statistics, quadrature variances and squeezing spectra.
Indeed, given Eq.~(\ref{eq:b1}) and assuming that the vacuum mode is uncorrelated with the squeezed input, \textit{i.e.}
$\langle
\hat a_1^\dagger
\hat v
\rangle
=
\langle
\hat a_1
\hat v
\rangle
=0$, and that the environmental field is in the vacuum state,  \textit{i.e.} $
\langle
\hat v^\dagger
\hat v
\rangle
=0$,
the expectation value of the output photon number is:
\begin{equation}
\langle
\hat n_{b_1}
\rangle
=
|S_{\rm eff}(\omega)|^2
\,N_s
=|S_{\rm eff}(\omega)|^2
\sinh^2 r
\end{equation}

It is proportional to the squeezed-state photon population and is modulated by the frequency-dependent transfer function of the coherent feedback network.
It provides information about the average energy carried by the output field, but it does not fully characterize its quantum properties.
To this end, relevant observables are the quadrature variances.
\\
To show this let us introduce the generalized quadrature:
\begin{equation}
\hat X_{\varphi}^{\rm out}(\omega)
=
\frac{
	e^{-i\varphi}\hat b_1(\omega)
	+
	e^{i\varphi}\hat b_1^{\dagger}(\omega)
}{\sqrt{2}}
\label{eq:gen}
\end{equation}
with $\varphi$ the homodyne angle.
Specifically, for $\varphi=0$ and
$\varphi=\pi/2$, Eq.~(\ref{eq:gen}) reduces to the canonical quadratures in Eq.~(\ref{eq:quad}). 
$\hat X_{\varphi}^{\rm out}(\omega)$ shows how the delayed beam splitter modifies the quantum fluctuations of the input field through both the magnitude and the phase of the effective scattering coefficients.
\\
We'll show this through the squeezing spectrum:
\begin{equation}
V_{\rm out}(\omega,\varphi)
=
\left\langle
\Delta \hat X^{\rm out}_{\varphi}(\omega)
\Delta \hat X^{\rm out}_{\varphi}(-\omega)
\right\rangle 
\end{equation}
where $
\Delta\hat X^{\rm out}_\varphi
=
\hat X^{\rm out}_\varphi
-
\langle
\hat X^{\rm out}_\varphi
\rangle
$.
In what follows we can assume, without loss of generality, that the field has zero mean, so that
$
\Delta\hat X^{\rm out}_\varphi(\omega)
=
\hat X^{\rm out}_\varphi(\omega)
$.
For Gaussian states, the fluctuations are completely independent of the average field amplitude.
\\
Defined as the spectral density of the quadrature fluctuations, $V_{\rm out}(\omega,\varphi)$ quantifies the amount of quantum noise reduction in a specific quadrature of the optical field, providing a frequency-resolved characterization of the quantum fluctuations of the output field. It is obtained from the Fourier transform of the two-time quadrature correlation function and represents the quantity measured experimentally in balanced homodyne detection.
\\
Indeed, let us consider the correlation between fluctuations at two different times:
$
	C(t,t',\varphi)=
	\left\langle
	\hat X_\varphi(t)
	\hat X_\varphi(t')
	\right\rangle
$.
For a stationary optical field, the statistical properties do not depend on the absolute observation time but only on the difference $\tilde{t}=t-t'$, consequently $C(t,t',\varphi)=C(\tilde{t},\varphi)$, so that:
\begin{equation}
	V_{\rm out}(\omega,\varphi)=
	\int_{-\infty}^{+\infty}
	d\tilde{t}
	e^{i\omega \tilde{t}}
	C(\tilde{t},\varphi)\nn
\end{equation}
Thus, finally, 
$V_{\rm out}(\omega,\varphi)
=
\left\langle
\hat X^{\rm out}_{\varphi}(\omega)
\hat X^{\rm out}_{\varphi}(-\omega)
\right\rangle $.
Moreover, since $[\hat b_1(\omega)]^\dagger=\hat b_1^\dagger(-\omega)$
we have:
\begin{equation}
\begin{aligned}
&\hat X_\varphi^{\rm out}(\pm\omega)
&=
\frac{1}{\sqrt2}
\left[
e^{-i\varphi}\hat b_1(\pm\omega)
+
e^{i\varphi}\hat b_1^\dagger(\mp\omega)
\right] \nn 
\end{aligned}
\end{equation}
The output squeezing spectrum therefore reads:
\begin{align}
V_{\rm out}(\omega,\varphi)
&=
\frac12
\Big[
e^{-2i\varphi}
\langle
\hat b_1(\omega)\hat b_1(-\omega)
\rangle
+
\langle
\hat b_1(\omega)\hat b_1^\dagger(\omega)
\rangle
\nonumber\\
&
+
\langle
\hat b_1^\dagger(-\omega)\hat b_1(-\omega)
\rangle
+
e^{2i\varphi}
\langle
\hat b_1^\dagger(-\omega)
\hat b_1^\dagger(\omega)
\rangle
\Big]
\label{eq:S_expand}
\end{align}
Since $
\langle
\hat v^\dagger(\omega)\hat v(\omega)
\rangle=0$,
$
\langle
\hat v(\omega)\hat v^\dagger(\omega)
\rangle=1$, $
\langle
\hat a\hat v
\rangle
=
\langle
\hat a^\dagger\hat v
\rangle
=0$,
the four terms are:
\begin{align}
\langle
\hat b_1(\omega)\hat b_1(-\omega)
\rangle
&=
S_{\rm eff}(\omega)
S_{\rm eff}(-\omega)
M_s\nn
\\
\langle
\hat b_1^\dagger(-\omega)
\hat b_1^\dagger(\omega)
\rangle
&=
S_{\rm eff}^*(\omega)
S_{\rm eff}^*(-\omega)
M_s^*\nn
\\
\langle
\hat b_1^\dagger(-\omega)
\hat b_1(-\omega)
\rangle
&=
|S_{\rm eff}(-\omega)|^2N_s+|N_{\rm eff}(\omega)|^2\nn
\\
\langle
\hat b_1(\omega)
\hat b_1^\dagger(\omega)
\rangle
&=
|S_{\rm eff}(\omega)|^2(N_s+1)\nn
\end{align}
Substituting these expressions into Eq.~(\ref{eq:S_expand}), and given that $|S_{\rm eff}(\omega)|^2+|N_{\rm eff}(\omega)|^2=1$, yields
\begin{align}
V_{\rm out}(\omega,\varphi)&
=
\frac12\left[1+(|S_{\rm eff}(\omega)|^2+|S_{\rm eff}(-\omega)|^2)N_s\right]
+\nn \\
&+\mathrm{Re}
\left[
e^{-2i\varphi}
S_{\rm eff}(\omega)
S_{\rm eff}(-\omega)
M_s
\right]
\label{eq:v}
\end{align}
so that three different contributions to the quadrature noise can be identified: the vacuum level $\frac12$; the phase-insensitive noise proportional to the photon population $N_s$; the phase-sensitive contribution proportional to the anomalous moment $M_s$, which is responsible for quadrature squeezing.
Writing the effective transfer function in polar form,
$
S_{\rm eff}(\omega)=
|S_{\rm eff}(\omega)|
e^{i\Phi(\omega)}
$
and the anomalous moment as
$
M_s(\omega)=
|M_s(\omega)|
e^{i\varphi_M}
$,
the interference term in the squeezing spectrum can be written as:
\begin{align}
&\mathrm{Re}
\left[
e^{-2i\varphi}
S_{\rm eff}(\omega)
S_{\rm eff}(-\omega)
M_s(\omega)
\right]=\nn \\
&|S_{\rm eff}(\omega)|
|S_{\rm eff}(-\omega)|
|M_s(\omega)|
\cos\left[
\Phi(\omega)
+
\Phi(-\omega)
+
\varphi_M-
2\varphi
\right]\nn
\end{align}
The phase of the output spectrum is therefore the sum of three contributions: the intrinsic squeezing phase $\varphi_M$ of the input state, the phases accumulated by the positive and negative-frequency components while propagating through the delayed feedback network and the phase $\varphi$ of the local oscillator used in homodyne detection.
\\
For a delayed beam-splitter, with a real impulse response, the transfer function satisfies the Hermitian symmetry
$
S_{\rm eff}(-\omega)=
S_{\rm eff}^{*}(\omega),
$
from which it follows that
$
\Phi(-\omega)=
-\Phi(\omega)
$.
In this case, the phase accumulated by the loop cancels between the positive and negative frequency sidebands. The delayed beam splitter therefore modifies the magnitude of the squeezing through the factor $|S_{\rm eff}(\omega)|^{2}$, while the ellipse orientation is determined exclusively by the intrinsic squeezing phase of the input state. On the contrary, if 
$S_{\rm eff}(-\omega)\ne S_{\rm eff}^{*}(\omega)$ does the feedback-induced phase contribute to a rotation of the squeezing ellipse.
\begin{figure}[h] 
	\includegraphics[width=0.8\columnwidth]{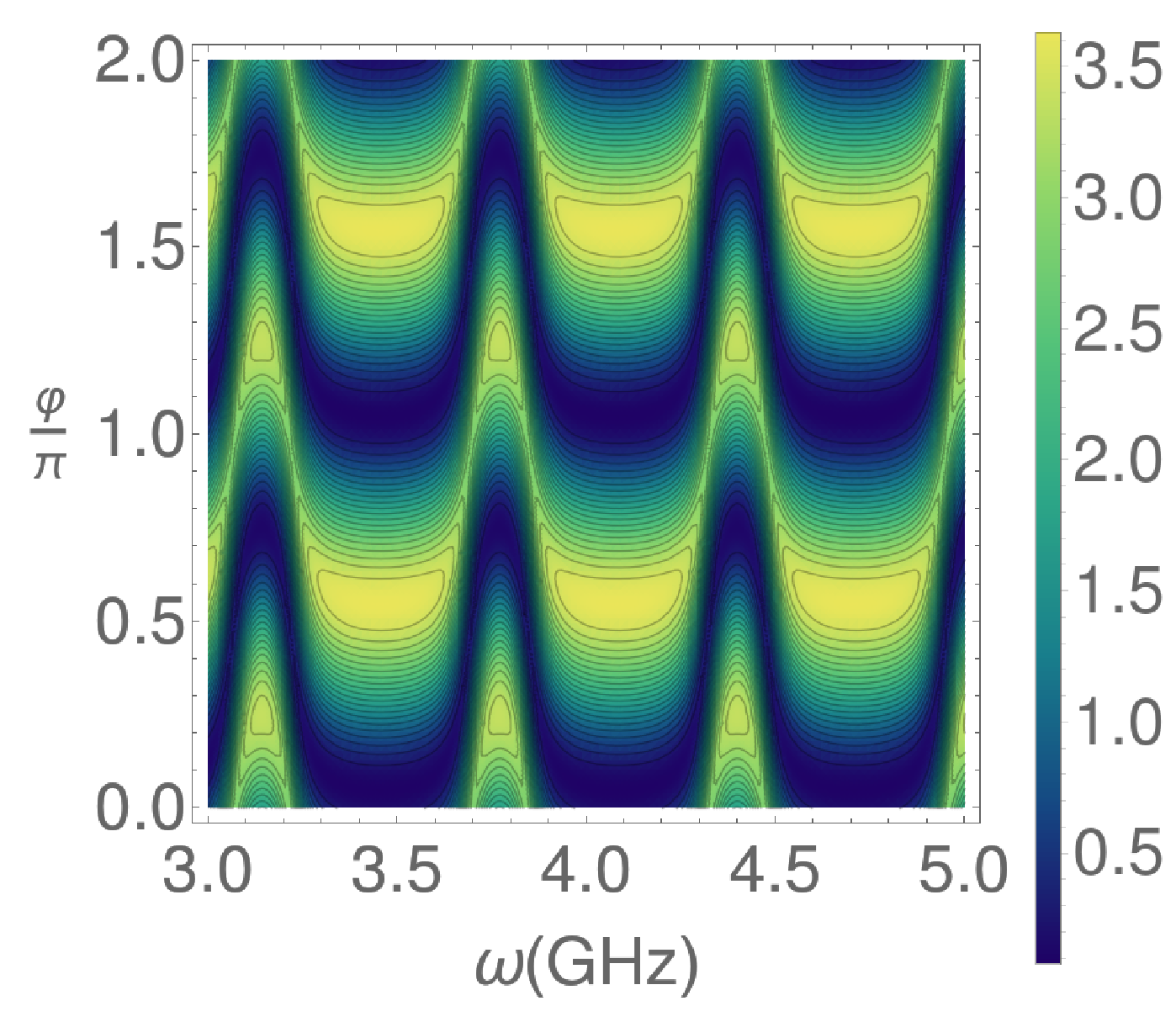} 
	\caption{Squeezing spectrum $V_{\rm out}(\omega,\varphi)$ for a squeezed state input with $r=1$, $\theta_s=0$ and a feedback line with $\tau=10 ns, \eta=0.9, \alpha=\frac{\pi}{4}$.}
	\label{fig:vphi1}
\end{figure}
\\
Fig.~\ref{fig:vphi1} directly shows this effect, plotting the output quadrature variance as a function of frequency \(\omega\) and homodyne angle \(\varphi\). For a given frequency, the minima of the $V_{\rm out}(\omega,\varphi)$ surface,  correspond to the optimally squeezed quadrature, while the maxima correspond to the anti-squeezed one. 
\begin{figure}[h]
	\includegraphics[width=1\columnwidth]{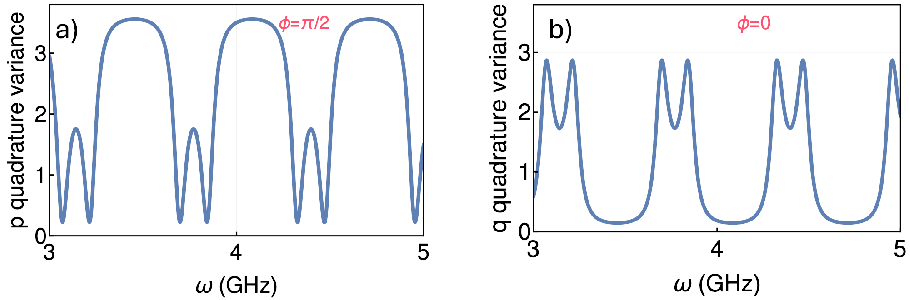} 
	\caption{Squeezing spectrum a) $V_{\rm out}(\omega,\frac{\pi}{2})$ and b) $V_{\rm out}(\omega,0)$ for a squeezed state input  with $r=1$, $\theta_s=0$ and a feedback line with $\tau=10 ns, \eta=0.9, \alpha=\frac{\pi}{4}$.}
	\label{fig:vquadp}
\end{figure}
For a given $\phi$ the variance changes with frequency since the delayed feedback modifies the effective scattering amplitude. 
The periodic structure is a natural consequence of the delay phase \(\omega\tau\). It is the quantum-noise counterpart of the frequency-selective interference that appears in the mean output intensity.

Enhancement or degradation of squeezing, depending on the interference conditions, is also shown in Fig.~\ref{fig:vquadp} for two conjugate quadratures.

\begin{figure}[h]
	\includegraphics[width=0.8\columnwidth]{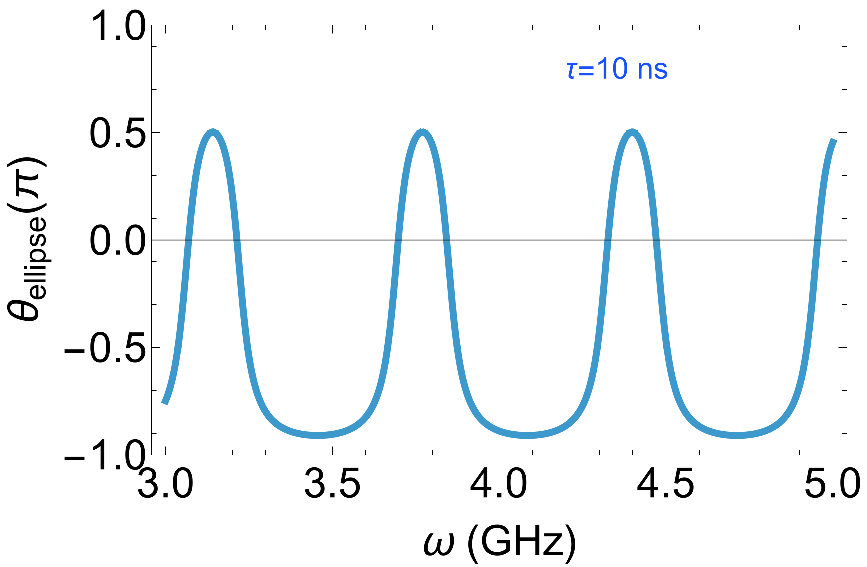}	
	\caption{\(\theta_{\mathrm{ellipse}}(\omega)\) versus frequency, showing how the feedback delay controls the rotation spectrally. Notice that if \(\theta_s\) describes the phase of the squeezing parameter, and \(\theta_{\mathrm{ellipse}}\) the physical orientation of the squeezed axis then, \(\theta_s=2\theta_{\mathrm{ellipse}}\).}
	\label{fig:winout2}
\end{figure}

\begin{figure}[h]
	\includegraphics[width=1\columnwidth]{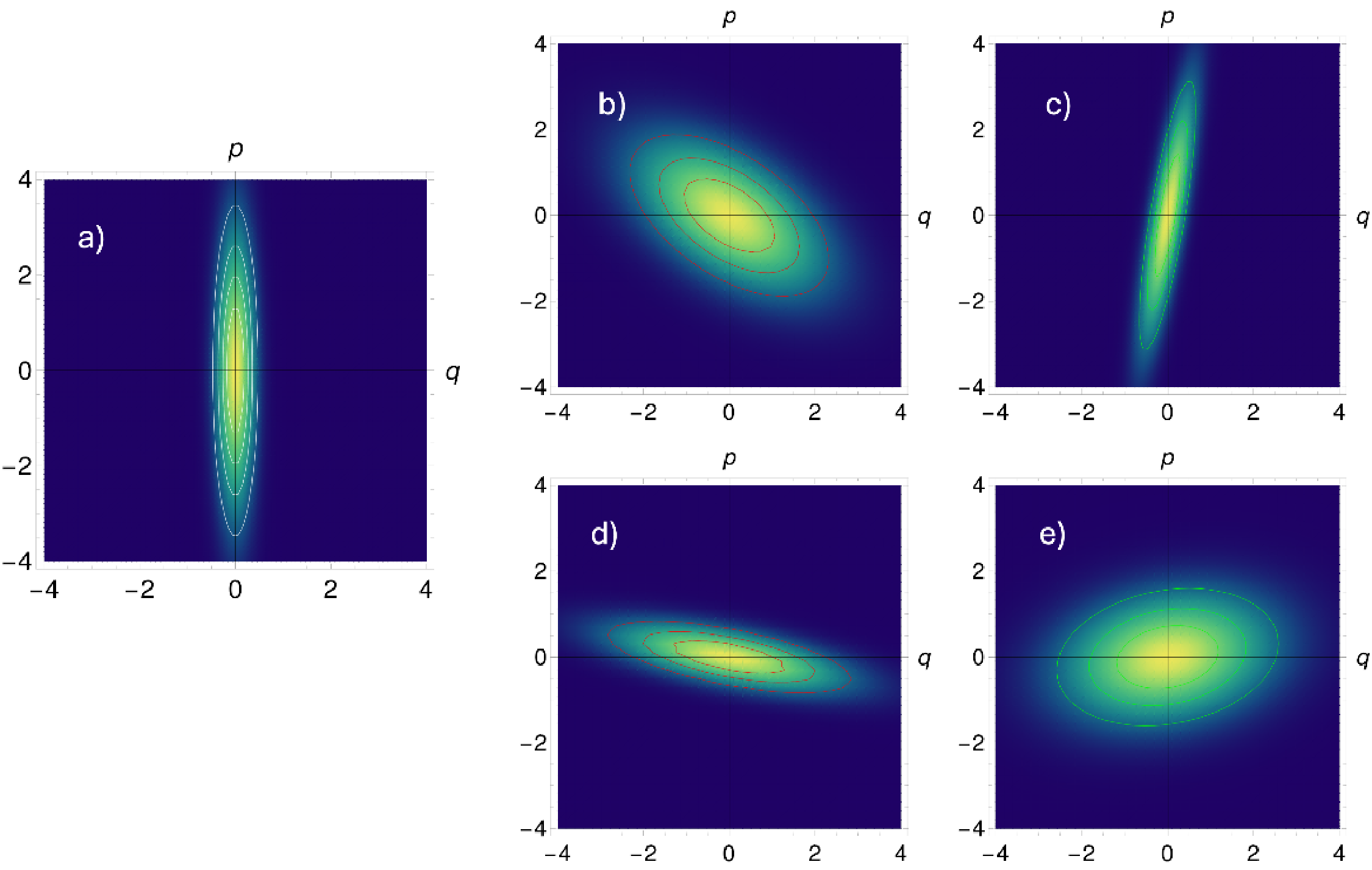}
	\caption{Input a) and output b-e) squeezing ellipses in the \((q,p)\) plane for a squeezed state input  with $r=1$, $\theta_s=0$ and a feedback line with $\tau=10 ns, \eta=0.9, \alpha=\frac{\pi}{4}$. For b) $\omega_o=4.3 GHz$ and $\tau=10 ns$; c) $\omega_o=3.5 GHz$ and $\tau=10 ns$; d) $\omega_o=4.3 GHz$ and $\tau=25 ns$; e) $\omega_o=3.5 GHz$ and $\tau=25 ns$}
	\label{fig:winout}
\end{figure}

In the derivation of Eq.~(\ref{eq:v}) the whole frequency dependence of both $|S_{\rm eff}(\omega)|$ and  $\Phi(\omega)$ has been retained.
If, on the other hand, the field occupies a sufficiently narrow frequency interval around a central frequency $\omega_0$ such that $ S_{\rm eff}(\omega) \simeq S_{\rm eff}(\omega_0)$ over its spectral bandwidth, one ends, as shown in Appendix~\ref{App out-var}, with:
\begin{equation}
V_{\rm out}(\omega,\varphi)=
|S_{\rm eff}(\omega)|^2
V_{\rm in}
\left[
\varphi-\Phi(\omega)
\right]
+
\frac{|N_{\rm eff}(\omega)|^2}{2}
\label{eq:output_variance_from_input1}
\end{equation}
where, for the input squeezed vacuum state, the variance:
\begin{equation}
V_{\rm in}(\varphi)=
\frac{1}{2}
\left[
\cosh(2r)-
\sinh(2r)
\cos\left(2\varphi-\theta_s\right)
\right]
\label{eq:input_squeezing_variance}
\end{equation}
describes the characteristic elliptical distribution of quantum fluctuations in phase space and provides direct information about the phase-space structure of the quantum state.
This, again, shows that the delayed beam splitter performs two distinct operations on the input quadrature variance: the factor $|S_{\rm eff}(\omega)|^2$ modifies the magnitude of the input fluctuations; the phase $\Phi(\omega)$ rotates the quadrature angle at which those fluctuations are observed.
The second term in Eq.~\eqref{eq:output_variance_from_input1} represents the vacuum fluctuations introduced by the lossy channel.
\\
Notice that the angle of the minimum-variance is
$\varphi_{\rm sq}(\omega)=
\Phi(\omega)
+
\frac{\theta_s}{2}
\label{eq:output_squeezing_angle}$.
\\
In the ideal lossless case, $|S_{\rm eff}(\omega)|=1$ and $N_{\rm eff}(\omega)=0$, the delayed beam splitter acts as a rotation in the phase space. The squeezing strength is therefore preserved, while the orientation of the squeezing ellipse is modified according to $\theta_s^{out}
\longrightarrow
\theta_s+2\Phi(\omega)$.
Since the effective phase $\Phi(\omega)$ depends on the delay through the factor
$e^{i\omega_0\tau}$ the delay provides a direct mechanism for controlling the orientation of the squeezing ellipse, as shown in Fig.~\ref{fig:winout2}.
\\
This effect is more clearly shown by the Wigner function as shown in Fig.~\ref{fig:winout}.
For a Gaussian state, the angular dependence of the quadrature variance is sufficient to reconstruct the covariance matrix $\boldsymbol{\sigma}_{in}$ and, together with the first moments, the corresponding Wigner function\cite{Wigner}, $W_{in}(q,p)$, as detailed in Appendix~\ref{App wig}:
\begin{equation}
W_{in}(q,p)=
\frac{1}{2\pi\sqrt{\det\boldsymbol{\sigma}_{in}}}
\exp
\left[
-\frac{1}{2}
(\mathbf x-\mathbf d)^T
\boldsymbol{\sigma}_{in}^{-1}
(\mathbf x-\mathbf d)
\right]
\label{eq:gaussian_wigner_function2}
\end{equation}
where $
\mathbf d=(
\langle\hat q\rangle,
\langle\hat p\rangle)^T
$ and $\mathbf{x}=(q,p)^T$.
For a squeezed vacuum state, it is centered at the origin and its characteristic elliptical shape is determined by the angular dependence of the homodyne quadrature variance.

\subsection{Hysteresis in the quantum variances} 
 By periodically modulating the squeezing strength $r=r(t)$, or the squeezing angle, $\theta_s=\theta_s(t)$, and measuring the corresponding input and output quadrature variances through time-resolved homodyne detection, one can construct the parametric trajectory $\bigl(V_{\rm in}(t),V_{\rm out}(t)\bigr)$ from the instantaneous variances $V_{\rm in/\rm out}(t)$. 
 The modulation frequency range depends on whether one uses an electronically controlled optical parametric oscillator (OPO), an electro-optic modulator or a directly modulated pump. A practical design would be in the range $10^2$ Hz $\div$ 10 kHz  \cite{PhysRevLett.129.033602}.

 The dynamical consequences of the delay can then be investigated directly at the level of quantum noise.
 
 For the instantaneous variance, assuming zero mean, $V_{\rm out}(t,\varphi) =
 \left\langle
 (\hat X^{\rm out}_{\varphi}(t))^2
 \right\rangle $ we have:
 \begin{equation}
 V_{\rm out}(t,\varphi)
 =\frac12+
 \left\langle
b_1^\dagger(t)b_1(t)
 \right\rangle +Re[e^{-2i\varphi} \left\langle
 b_1(t)b_1(t)
 \right\rangle]
 \end{equation}
 
The appearance of a finite loop provides an experimentally accessible indication of memory effects in the quantum fluctuations. The variance hysteresis complements the conventional characterization of a delayed beam splitter through its frequency-dependent scattering response.
 
\section{Conclusions}
The analysis developed in the present work demonstrates that a beam splitter embedded in a coherent delayed feedback loop may constitute considerably more than a passive optical component. The interplay between coherent interference, finite propagation delay, and quantum fluctuations gives rise to a programmable optical response that can be exploited in several areas of quantum photonics. In particular, the frequency dependence of the effective transfer function allows the spectral properties of the transmitted field to be engineered without introducing active gain or measurement-induced back action. 

The frequency dependence of the delayed network suggests its use as a quantum diagnostic device.
A frequency scan of the output homodyne variance provides simultaneous access to the frequency-dependent attenuation and phase response of the coherent-feedback network. Once the effective transfer function has been independently calibrated, the measured output spectra may provide direct information about the statistical properties of the incident quantum field.

For Gaussian states, the transformation of the second-order moments allows the squeezing spectrum and covariance matrix of the input field to be reconstructed from output measurements. Since the delay modifies the spectral response in a well-defined manner, the device effectively performs a controlled preprocessing of the optical field before its analysis by standard homodyne or heterodyne detection techniques.

Beyond state reconstruction, the sensitivity of the interference pattern to phase accumulation indicates potential applications in precision measurements of optical path length, refractive-index variations, or environmental perturbations affecting the propagation delay.

By combining several delayed beam splitters with different delay times or coupling ratios, one may synthesize complex transfer functions analogous to those employed in classical signal processing, while fully preserving quantum coherence.
Such architectures provide a promising route toward reconfigurable quantum photonic circuits in which the optical response can be engineered without relying on optical nonlinearities.

Finally, an attractive perspective opened by the present theoretical framework concerns the optimization of coherent optical networks through modern computational techniques. 
Machine-learning and neural-network algorithms provide a natural approach to explore the large parameter space of the device and identifying configurations that optimize desired performance metrics, such as transmission efficiency, squeezing enhancement, spectral filtering. 

In this context, delayed coherent-feedback beam splitters may be regarded as elementary programmable nodes of quantum photonic networks, in which adaptive optimization algorithms assist the design and operation of complex optical architectures while preserving the fundamental advantages of coherent quantum interference.

The developed theoretical framework encompasses a broad class of passive coherent-feedback networks and can be readily generalized to describe realistic integrated and fiber-based implementations, as detailed in the Appendix~\ref{App fiber}.

\section*{Acknowledgments}
We thank Prof. M. Zitelli for insightful discussions. 
\\
We acknowledge financial support from HORIZON-ERC-2023-ADG HYPERSPIM ‘Optoelectronic and all-optical hyperspin machines for large-scale computing’ no. 101139828

\appendix
\section{Beam Splitter unitary \label{App BS}}

To show how the beam splitter unitary $
\hat{U}_{\mathrm{BS}}(\theta,\phi)=\exp\!\left[ \theta \left( e^{i\phi}\,\hat{a}^\dagger \hat{b} - e^{-i\phi}\,\hat{b}^\dagger \hat{a} \right) \right]$ generates the mode transformation in Eq.~(\ref{eq:trasf}) we make use, in the Heisenberg picture, of the Baker–Campbell–Hausdorff (BCH) relation \cite{Gilmore1974,SakuraiNapolitano2017,NielsenChuang2010}.
\\
We compute the transformation of $\hat{a}$ , $\hat{U}_{\mathrm{BS}}^\dagger \hat{a} \hat{U}_{\mathrm{BS}}$ using the identity
\begin{equation}
e^{-\hat{G}} \hat{a} e^{\hat{G}} 
= \hat{a} + [\hat{a},\hat{G}] + \frac{1}{2!}[[\hat{a},\hat{G}],\hat{G}] + \cdots,
\end{equation}
With $\hat{G} = \theta \left( e^{i\phi}\,\hat{a}^\dagger \hat{b} - e^{-i\phi}\, \hat{b}^\dagger \hat{a}  \right)$ we evaluate the commutators:
\begin{align}
[\hat{a},\hat{G}] &= \theta e^{i\phi}\hat{b} \nn \\
[[\hat{a},\hat{G}],\hat{G}] &= -\theta^2 \hat{a} \nn \\
[[[\hat{a},\hat{G}],\hat{G}],\hat{G}] &= -\theta^3 e^{i\phi}\hat{b} \nn \;\;\text{etc.}
\end{align}
\\
These generate the series:
\begin{equation}
\hat{c}
= \hat{a} \left( 1 - \frac{\theta^2}{2!} + \frac{\theta^4}{4!} - \cdots \right)
+ e^{i\phi}\hat{b} \left( \theta - \frac{\theta^3}{3!} + \frac{\theta^5}{5!} - \cdots \right).
\end{equation}
\\
which are nothing but the Taylor expansions of cosine and sine, so that $\hat{c}
= \cos\theta\,\hat{a} + e^{i\phi}\sin\theta\,\hat{b}$.
\\
Similarly, one finds $\hat{d}= -e^{-i\phi}\sin\theta\,\hat{a} + \cos\theta\,\hat{b}$ so that, finally:
\begin{align}
&\hat{c}= \cos\theta\,\hat{a} + e^{i\phi}\sin\theta\,\hat{b} \quad &\hat{d}= -e^{-i\phi}\sin\theta\,\hat{a} + \cos\theta\,\hat{b}\nn \\
&\hat{c}^\dagger= \cos\theta\,\hat{a}^\dagger + e^{-i\phi}\sin\theta\,\hat{b}^\dagger \quad &\hat{d}^\dagger= -e^{i\phi}\sin\theta\,\hat{a}^\dagger + \cos\theta\,\hat{b}^\dagger
\end{align}
\\
Notice that $a^\dag b-b^\dag a$ is anti Hermitian, $(a^\dag b-b^\dag a)^{\dag}=-(a^\dag b-b^\dag a)$ so that $B^{\dag}=e^{-\theta(a^\dag b-b^\dag a)}$  meaning that $BB^{\dag}=\mathbb{I}$.

\subsection{Phase-space representation and Gaussian states}
The derivation of the operator in Eq.~(\ref{eq:UBS}) follows the general approach where N bosonic modes are associated with a tensor product Hilbert space $\mathcal{H}^{\otimes N}=\otimes^N_{k=1}\mathcal{H}_k$ and corresponding N pairs of bosonic annihilation and creation field operators $\{\hat{a}_k,\hat{a}^\dagger_k\}^N_{k=1}$. Arranged in a vectorial operator $\hat{e}:=\{\hat{a}_1,\hat{a}^\dagger_1,\hat{a}_2,\hat{a}^\dagger_2, ....., \hat{a}_N,\hat{a}^\dagger_N\}^T$, they satisfy the bosonic commutation relations:
\begin{equation}
\left[\hat{e}_i,\hat{e}_j\right]=\Omega_{ij},\quad \quad (i,j=1,....,2N)
\label{eq:comm}
\end{equation}
Here $\Omega_{ij}$ is the generic element of the $2N \times 2N$ symplectic form:
\[\Omega:=\oplus_{k=1}^N \omega=\begin{bmatrix}
\omega       &  &   \\
& . &  &\\
&  & . &\\
&  & &\omega
\end{bmatrix} \quad \quad \omega:=\begin{bmatrix}
0   &  1   \\
-1 & 0 
\end{bmatrix}\]
The single-mode Hilbert space $\mathcal{H}_k$ is spanned by a countable basis $\{|n\ra\}_{n=0}^\infty$, the Fock or number state basis, composed by the eigenstates of the number operator $\hat{n}:=\hat{a^\dagger\hat{a}}$,
i.e., $\hat{n}|n\ra=n|n\ra$. Over these states the action of the bosonic operators is well-defined, being determined by the bosonic
commutation relations. In particular: \(\hat{a}|0\ra=0, \hat{a}|n\ra=\sqrt{n}|n-1\ra \quad \text{for} \quad n\geq 1\) and
\(\hat{a}^\dag|n\ra=\sqrt{n+1}|n+1\ra \quad \text{for} \quad n\geq 0\).

Besides the bosonic field operators, the system may, as well, be described by another kind of field operators: the quadrature field operators $\{\hat{q}_k, \hat{p}_k\}_{k=1}^N$:
\begin{equation}
\hat{q}_k
=
\frac{\hat{a}_k+\hat{a}_k^\dagger}{\sqrt{2}},
\qquad
\hat{p}_k
=
i\frac{\hat{a}_k^\dagger-\hat{a}_k}{\sqrt{2}}
\label{eq:quad}
\end{equation}
that, derived from the decomposition $\hat{a}_k:=\frac{1}{\sqrt{2}}(\hat{q}_k+i\hat{p}_k)$, can be formally arranged in the vector
\(\hat{R}:=\{\hat{q}_1,\hat{p}_1,\hat{q}_2,\hat{p}_2, ....., \hat{q}_N,\hat{p}_N\}^T\).

They represent dimensionless canonical observables of the system and act like the position and momentum operators of the quantum harmonic oscillator. They satisfy the canonical commutation relations:
\begin{equation}
[\hat R_i,\hat R_j] = i\Omega_{ij}
\label{eq:comx}
\end{equation}
easily derivable from the commutator relations in Eq.~(\ref{eq:comm}). 
\\
This implies that an $N$-mode quantum system admits two mutually equivalent descriptions.
A \textit{Hilbert-space description}, through a density operator $\hat{\rho} : \mathcal{H}^{\otimes N} \rightarrow\mathcal{H}^{\otimes N}$
and a \textit{phase-space description}, where the same state is represented by a quasiprobability distribution \(W(\mathbf{x})\) on the configuration space  \(\mathcal{K}=\mathbb{R}^{2N}\) of the $N$ modes, whose coordinates are \(\mathbf{x}=(q_1,p_1,\ldots,q_N,p_N)^T\).

The invertible mapping between the two is established through the Weyl transform and the Wigner function. 
Indeed, given the multimode displacement operator:
\[
\hat{D}(\boldsymbol{\xi})
=
\exp\!\left(
i\,\boldsymbol{\xi}^{T}\Omega\hat{\mathbf{R}}
\right),
\qquad
\boldsymbol{\xi}\in\mathbb{R}^{2N}.
\]
and the characteristic function associated with a quantum state
$\hat{\rho}$: 
\(
\chi(\boldsymbol{\xi})
=
\mathrm{Tr}
\!\left[
\hat{\rho}\,
\hat{D}(\boldsymbol{\xi})
\right]
\),
the Wigner function is obtained through a symplectic Fourier transform,
\[
W(\mathbf{x})
=
\frac{1}{(2\pi)^{2N}}
\int_{\mathbb{R}^{2N}}
d^{2N}\boldsymbol{\xi}\,
e^{-i\boldsymbol{\xi}^{T}\Omega\mathbf{x}}
\chi(\boldsymbol{\xi}).
\]
where each point $\mathbf{x}\in\mathcal{K}$ represents a possible classical configuration of the $N$ oscillators. 

The most relevant quantities that characterize the Wigner representations, $\chi(\xi)$  or $W(x)$, are the statistical moments of the quantum state. 
In particular, the first moment, \textit{i.e.} the mean value $\mathbf{d}=\bar{R}:=\la \hat{R}\ra=Tr(\hat{R}\hat{\rho})$, and the second moment, \textit{i.e.} the covariance matrix $\boldsymbol{\sigma}$, with $\sigma_{ij}=\frac{1}{2}\la\{\Delta \hat{R}_i,\Delta \hat{R}_j\}\ra=
\frac12
\left\langle
\hat{R}_i\hat{R}_j
+
\hat{R}_j\hat{R}_i
\right\rangle-
\langle\hat{R}_i\rangle
\langle\hat{R}_j\rangle
$ 
where $\Delta\hat{R}_i:=\hat{R}_i-\la\hat{R}_i\ra$ and $\{,\}$ is the anti-commutator, are sufficient for a complete characterization of Gaussian states. They are defined as bosonic states whose Wigner representation is Gaussian, i.e., 
\begin{equation}
\chi(\xi)=\text{exp}[-\frac{1}{2}\xi^T(\Omega \boldsymbol{\sigma} \Omega^T)\xi- i(\Omega\mathbf{d})^T]
\end{equation}

\begin{equation}
W(x)=\frac{\text{exp}[-\frac{1}{2}(x-\mathbf{d})^T\boldsymbol{\sigma}^{-1}(x-\mathbf{d})]}{(2\pi)^N\sqrt{\text{det} \boldsymbol{\sigma}}}
\end{equation}

Owing to the fact that Gaussian states are entirely determined by a displacement vector $\mathbf{d}$ and a covariance matrix $\boldsymbol{\sigma}$, Gaussian unitaries, \textit{i.e.} transformations that preserve the Gaussian character of the states on which it acts, can be conveniently characterized through their action on these quantities.

Specifically, Gaussian unitaries are described by an affine map: \((M,\boldsymbol{\sigma},\mathbf{d}):\tilde{\boldsymbol{\sigma}}=M\boldsymbol{\sigma}M^T,\tilde{\boldsymbol{d}}=M\boldsymbol{d}+\boldsymbol{d'}\) where M is a 2N x 2N real matrix. Since this transformation must preserve the commutation relations in Eq.~(\ref{eq:comx}), the matrix M must be symplectic, i.e., $M\Omega M^T=\Omega$.

For a beam splitter the symplectic matrix $M\equiv S_{BS}(\theta,\phi)$ is:
\begin{equation}
\begin{aligned}
&S_{\mathrm{BS}}(\theta,\phi)
=\\
&\begin{pmatrix}
\cos\theta & 0 & \cos\phi\,\sin\theta & -\sin\phi\,\sin\theta \\
0 & \cos\theta & \sin\phi\,\sin\theta & \cos\phi\,\sin\theta \\
-\cos\phi\,\sin\theta & -\sin\phi\,\sin\theta & \cos\theta & 0 \\
\sin\phi\,\sin\theta & -\cos\phi\,\sin\theta & 0 & \cos\theta
\end{pmatrix}
\end{aligned}
\end{equation}

It represents a rotation in phase space that mixes the quadratures of the two modes while preserving the canonical commutation relations.

\section{Preservation of the bosonic commutation relations}\label{App loss}

From the viewpoint of quantum optics, attenuation cannot be described solely by a reduction of the field amplitude. A purely dissipative transformation would not preserve the bosonic commutation relations of the field operators. Instead, every lossy element must be regarded as being coupled to additional environmental modes, which are assumed to be in the vacuum state. A convenient and widely used description, models the propagation loss as an equivalent beam splitter where the transmitted field corresponds to the attenuated optical signal while the second input port is occupied by the vacuum field.

Let us consider the feedback relation in the presence of losses,

\begin{equation}
\hat a_2(t)
=
\sqrt{\eta}\,e^{i\alpha}\,\hat b_2(t-\tau)
+
\sqrt{1-\eta}\,\hat v(t-\tau_v),
\end{equation}

where:
\begin{itemize}
	\item $0 \le \eta \le 1$ is the transmission coefficient of the feedback loop,
	\item $\alpha$ is a phase shift,
	\item $\hat v(t)$ is an environmental vacuum operator.
\end{itemize}

The role of the vacuum operator is to guarantee that the effective mode $\hat a_2(t)$ still satisfies the bosonic commutation relations.
\\
Recall that a bosonic field operator must satisfy
\begin{equation}
[\hat a_2(t),\hat a_2^\dagger(t')]
=
\delta(t-t').
\end{equation}
\\
Suppose first that the vacuum contribution were absent. Then one would have
\begin{equation}
\hat a_2(t)
=
\sqrt{\eta}\,e^{i\phi}\,\hat b_2(t-\tau).
\end{equation}
The commutator would become
\begin{align}
[\hat a_2(t),\hat a_2^\dagger(t')]
=
\eta
[\hat b_2(t-\tau),\hat b_2^\dagger(t'-\tau)]=\eta\,\delta(t-t')\nn 
\end{align}
Therefore the canonical commutation relation would be violated whenever $\eta < 1$.
Physically, attenuation alone shrinks the commutator and destroys the proper bosonic algebra.

Now include the delayed vacuum operator:
\begin{equation}
\hat a_2(t)
=
\sqrt{\eta}\,e^{i\phi}\,\hat b_2(t-\tau)
+
\sqrt{1-\eta}\,\hat v(t-\tau_v).
\end{equation}
Assume that the environmental mode satisfies
\begin{equation}
[\hat v(t),\hat v^\dagger(t')]
=
\delta(t-t'),
\end{equation}
and that it is independent of the system field,
\begin{equation}
[\hat v(t),\hat b_2^\dagger(t')]
=
0.
\end{equation}
The commutator of $\hat a_2$ then becomes
\begin{align}
[\hat a_2(t),\hat a_2^\dagger(t')]
&=
\eta
[\hat b_2(t-\tau),\hat b_2^\dagger(t'-\tau)]
+\nn \\
&+(1-\eta)
[\hat v(t-\tau_v),\hat v^\dagger(t'-\tau_v)] \nn \\
&=
\eta\,\delta(t-t')
+
(1-\eta)\,\delta(t-t')\nn  \\
&=
\delta(t-t').
\end{align}
Thus the canonical bosonic commutation relation is exactly preserved.

\section{Quadrature variances} \label{App wig}
Given
$
V_{xy}=
\frac{1}{2}
\left\langle
\Delta\hat x\Delta\hat y
+
\Delta\hat y\Delta\hat x
\right\rangle$ 
the quadrature variance can be expressed as
\begin{equation}
V(\varphi)=
V_{qq}\cos^2\varphi
+
V_{pp}\sin^2\varphi
+
2V_{qp}\sin\varphi\cos\varphi
\label{eq:quadrature_variance_covariance}
\end{equation}
or, equivalently, as
\begin{equation}
V(\varphi)=
\frac{V_{qq}+V_{pp}}{2}
+
\frac{V_{qq}-V_{pp}}{2}\cos(2\varphi)
+
V_{qp}\sin(2\varphi)
\label{eq:quadrature_variance_angle}
\end{equation}

For the squeezed vacuum, using:
\begin{equation}
\cos(2\varphi-\theta_s)=
\cos(2\varphi)\cos\theta_s
+
\sin(2\varphi)\sin\theta_s,
\end{equation}
the covariance-matrix elements are:
\begin{align}
V_{qq}&=
\frac{1}{2}
\left[
\cosh(2r)-
\sinh(2r)\cos\theta_s
\right]\nn \\
V_{pp}&=
\frac{1}{2}
\left[
\cosh(2r)
+
\sinh(2r)\cos\theta_s
\right] \\
V_{qp}&=
-\frac{1}{2}
\sinh(2r)\sin\theta_s\nn
\end{align}

These quantities completely determine the covariance matrix 
\begin{equation}
\boldsymbol{\sigma}=
\begin{pmatrix}
V_{qq} & V_{qp}\\
V_{qp} & V_{pp}
\end{pmatrix}
\end{equation}
of the squeezed input state and, consequently, its Wigner function. 
For a single-mode Gaussian state it results
\begin{equation}
W_{in}(q,p)=
\frac{1}{2\pi\sqrt{\det\boldsymbol{\sigma}_{in}}}
\exp
\left[
-\frac{1}{2}
(\mathbf x-\mathbf d)^T
\boldsymbol{\sigma}_{in}^{-1}
(\mathbf x-\mathbf d)
\right]
\label{eq:gaussian_wigner_function}
\end{equation}
where $
\mathbf d=(
\langle\hat q\rangle,
\langle\hat p\rangle)^T
$ and $\mathbf x=(q,p)^T$.
For a squeezed vacuum state, it is centered at the origin and its characteristic elliptical shape is determined by the angular dependence of the homodyne quadrature variance.

The same reconstruction procedure can be applied to the output field of the delayed coherent-feedback beam splitter. By measuring the output quadrature variance
$V_{\rm out}(\varphi,\omega)$ as a function of the homodyne angle and, where appropriate, of the analysis frequency, one can reconstruct the corresponding output covariance matrix,
$
\boldsymbol{\sigma}_{\rm out}(\omega)
$
and hence obtain the frequency-dependent Gaussian Wigner function
$W_ {\rm out}(q,p;\omega)$.

\section{Output variance \label{App out-var}}
Consider a single narrow-band mode at frequency $\omega$ for which:
 \begin{equation}
 \hat b_1(\omega) = S_{\rm eff}(\omega)\hat a_1(\omega) + N_{\rm eff}(\omega)\hat v(\omega)
 \label{eq: b1n}
 \end{equation}
and:
\begin{align}
&\hat q_{\rm in}=
\frac{\hat a_1+\hat a_1^\dagger}{\sqrt{2}},
\qquad
\hat p_{\rm in}=
\frac{\hat a_1-\hat a_1^\dagger}{i\sqrt{2}}\nn \\
&\hat q_{\rm out}=
\frac{\hat b_1+\hat b_1^\dagger}{\sqrt{2}},
\qquad
\hat p_{\rm out}=
\frac{\hat b_1-\hat b_1^\dagger}{i\sqrt{2}}.
\end{align}

Given,
\begin{equation}
S_{\rm eff}(\omega)=|S_{\rm eff}(\omega)|e^{\phi_{\rm eff}(\omega)}
\quad
\rm and
\quad
N_{\rm eff}(\omega)=|N_{\rm eff}(\omega)|e^{\phi_{\rm N}(\omega)}\nn
\end{equation}
rewriting $\hat q_{\rm out}$ and $\hat p_{\rm out}$ using \ref{eq: b1n}), we end with:
\begin{equation}
\hat{\mathbf{x}}_{\rm out}(\omega)\equiv(\hat q_{\rm out},\hat p_{\rm out}) =
M(\omega)\hat{\mathbf{x}}_{\rm in}(\omega)
+
M_v(\omega)\hat{\mathbf{x}}_v(\omega)
\label{eq:quadrature_transformation1}
\end{equation}
where
\begin{equation}
M(\omega)=
|S_{\rm eff}(\omega)|
R[\Phi(\omega)]
\end{equation}
and
\begin{equation}
M_v(\omega)=
|N_{\rm eff}(\omega)|
R[\phi_N(\omega)]
\end{equation}
with the rotation matrices
\begin{equation}
R(\theta)=
\begin{pmatrix}
\cos\theta & -\sin\theta\\
\sin\theta & \cos\theta
\end{pmatrix}
\end{equation} 
\\
Moreover, given the input covariance matrix: 
\begin{equation} \boldsymbol{\sigma}_{\rm in} = \left\langle \hat{\mathbf{x}}_{\rm in} \hat{\mathbf{x}}_{\rm in}^{T} \right\rangle 
\end{equation}
and the environmental vacuum one:
\begin{equation}
\boldsymbol{\sigma}_{v}=
\frac{1}{2}
\mathbb{I}_2
\end{equation}
the output covariance matrix is
\begin{align}
\boldsymbol{\sigma}_{\rm out}(\omega) &= |S_{\rm eff}(\omega)|^2 R[\Phi(\omega)] \boldsymbol{\sigma}_{\rm in} R^T[\Phi(\omega)]+\frac{|N_{\rm eff}|^2}{2}\mathbb{I}_2
\label{eq:sout}
\end{align} 
This equation is the central result for the transformation of the Gaussian fluctuations through the delayed beam splitter.
In its derivation we used the statistical independence of the input and environmental vacuum
$\langle
\mathbf x_{\rm in}
\mathbf x_v^T
\rangle=0.$
\\
Moreover, introducing the unit vector:
$
\mathbf u_\varphi=
\begin{pmatrix}
\cos\varphi\
\sin\varphi
\end{pmatrix}^T
$
the quadrature
$
\hat X_\varphi=
\hat q\cos\varphi
+
\hat p\sin\varphi
$ 
can be written compactly as:
\begin{equation}
\hat X_\varphi=
\mathbf u_\varphi^T\hat{\mathbf{x}}
\end{equation}
Thus, $\mathbf u_\varphi$ simply specifies the direction in phase space onto which the quadrature vector is projected.
\\
The mean value of the measured quadrature is
\begin{equation}
\langle\hat X_\varphi\rangle=
\mathbf u_\varphi^T
\langle\hat{\mathbf{x}}\rangle
\end{equation}
and the variance measured by the homodyne detector is
\begin{equation}
V(\varphi)=
\left\langle
(\hat X_\varphi)^2
\right\rangle=\left\langle
\left(
\mathbf u_\varphi^T
\hat{\mathbf{x}}
\right)^2
\right\rangle
\end{equation}

Since $\mathbf u_\varphi$ is a vector of ordinary numbers rather than operators, it can be taken outside the quantum expectation value, so that:
\begin{equation}
V(\varphi)=
\mathbf u_\varphi^T
\left\langle
\hat{\mathbf{x}}
\hat{\mathbf{x}}^T
\right\rangle
\mathbf u_\varphi=\mathbf u_\varphi^T
\boldsymbol{\sigma}
\mathbf u_\varphi
\label{eq:variance_projection2}
\end{equation}

We can then write:
\begin{equation}
V_{out}(\varphi)=
\mathbf u_\varphi^T
\boldsymbol{\sigma}_{out}
\mathbf u_\varphi
\label{eq:variance_projection3}
\end{equation}
and using Eq: \ref{eq:sout}) we end with:
\begin{equation}
V_{\rm out}(\varphi,\omega)=
|S_{\rm eff}(\omega)|^2
V_{\rm in}
\left[
\varphi-\Phi(\omega)
\right]
+
\frac{|N_{\rm eff}(\omega)|^2}{2}
\label{eq:output_variance_from_input2}
\end{equation}

\section{Towards a practical pealization of a feedback-driven beam splitter}\label{App fiber}

The theoretical framework developed in this work is sufficiently general to describe a broad class of passive coherent-feedback networks. Throughout the analysis, the beam splitter has been modeled as an ideal lumped optical element characterized by constant transmission and reflection coefficients. While capturing the essential physics of delayed coherent interference, it can be naturally extended to realistic integrated or fiber-based implementations.

\begin{figure}[h]
	\includegraphics[width=0.8\columnwidth]{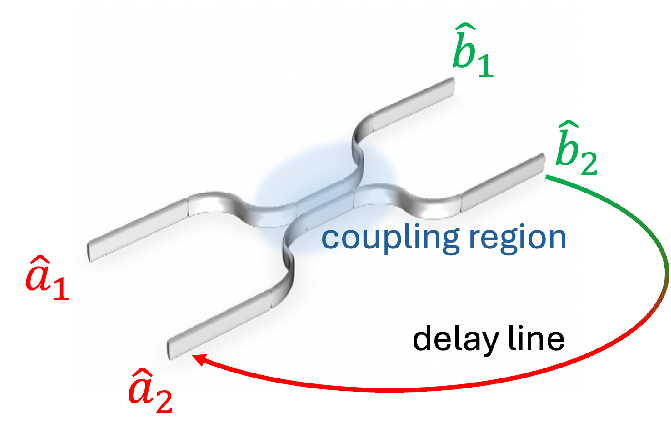}  
	\caption{Schematic a fiber directional coupler with a feedback delay line. }
	\label{fig:fiber}
\end{figure}

A particularly attractive realization is provided by a fiber directional coupler, in which the beam splitter, shown in Fig, \ref{fig:fiber}, is realized by two evanescently coupled optical waveguides. In contrast to the lumped description, the optical fields exchange energy continuously along the coupling region, whose dynamics are governed by coupled-mode theory. Denoting by $\hat a_1(z)$ and $\hat a_2(z)$ the slowly varying field operators propagating along the two fibers, their evolution is described by
\[
i\frac{d\hat a_1(z)}{dz}
=
\beta_1\hat a_1(z)
+\kappa\hat a_2(z)
\]

\[
i\frac{d\hat a_2(z)}{dz}
=
\beta_2\hat a_2(z)
+\kappa\hat a_1(z)
\]
where $\beta_{1,2}$ are the propagation constants and $\kappa$ is the coupling coefficient between the two waveguides.

For identical fibers, $\beta_1=\beta_2=\beta$, the coupled-mode equations can be solved analytically, yielding
\[
\begin{pmatrix}
\hat b_1\\
\hat b_2
\end{pmatrix}
=
e^{-i\beta L_c}
\begin{pmatrix}
\cos(\kappa L_c)
&
-i\sin(\kappa L_c)
\\
-i\sin(\kappa L_c)
&
\cos(\kappa L_c)
\end{pmatrix}
\begin{pmatrix}
\hat a_1\\
\hat a_2
\end{pmatrix}
\]
where $L_c$ denotes the coupling length. The effective transmission and reflection coefficients are therefore
\[
t=\cos(\kappa L_c),
\qquad
r=-i\sin(\kappa L_c)
\]
showing that the ideal beam splitter is recovered as the special case
$
\kappa L_c=\frac{\pi}{4}
$
for which
$
|t|=|r|=\frac{1}{\sqrt2}.
$

The coherent feedback is then implemented by routing one output of the directional coupler back into the second input through an optical delay line,

\[
\hat a_2(t)
=
\hat b_2(t-\tau)
\]
where $\tau=\frac{nL}{c}$
is determined by the optical path length $L$ and the group refractive index $n$ of the fiber or waveguide.

Within this framework, the recursive solution derived in the previous sections remains formally unchanged. The output field can still be expressed in the linear form
\[
\hat b(\omega)
=
S_{\mathrm{eff}}(\omega)\hat a(\omega)
+
N_{\mathrm{eff}}(\omega)\hat v(\omega)
\]
where the effective transfer function is now determined by the physical properties of the directional coupler,
\[
S_{\mathrm{eff}}(\omega)
=
\frac{\cos(\kappa L_c)}
{1+i\sin(\kappa L_c)e^{i\omega\tau}}
\]
up to an overall phase convention.

From an experimental perspective, fiber-based implementations operating at the telecommunications wavelength of approximately $1550\,\mathrm{nm}$ constitute a particularly attractive platform. Commercial fused-fiber couplers provide nearly ideal $50{:}50$ splitting ratios with insertion losses below a few tenths of a decibel, while fiber delay lines ranging from a few centimeters to several tens of meters allow delay times extending from hundreds of picoseconds to hundreds of nanoseconds. Such values are fully compatible with the operating regime investigated in the present work and permit direct observation of the interference minima, photon-number oscillations, and frequency-dependent quadrature squeezing predicted by the theory.

More generally, the present analysis is equally applicable to integrated photonic platforms based on silicon, silicon nitride, or thin-film lithium niobate, where directional couplers and spiral waveguide delay lines can be fabricated on a single chip. In these systems, the coherent-feedback architecture considered here may provide a compact and scalable approach to engineering quantum optical interference, manipulating quantum fluctuations, and tailoring the spectral properties of Gaussian optical states.

\subsection{Solution of the coupled-mode equations for identical fibers}

The operation of a fiber directional coupler is described by coupled-mode theory. Let
$\hat a_1(z)$ and $\hat a_2(z)$ denote the slowly varying annihilation operators
of the optical fields propagating along two parallel waveguides. Their evolution
along the propagation direction $z$ is governed by the coupled equations

\begin{equation}
\frac{d\hat a_1(z)}{dz}
=
-i\beta_1\hat a_1(z)
-i\kappa\hat a_2(z),
\label{eq:CMT1}
\end{equation}

\begin{equation}
\frac{d\hat a_2(z)}{dz}
=
-i\beta_2\hat a_2(z)
-i\kappa\hat a_1(z),
\label{eq:CMT2}
\end{equation}
where $\beta_{1,2}$ are the propagation constants of the two waveguides and $\kappa$ is the evanescent coupling coefficient.

For identical fibers $\beta_1=\beta_2=\beta$ the common propagation phase can be eliminated by introducing the slowly varying
operators
\[
\hat a_j(z)
=
e^{-i\beta z}\hat c_j(z)
\qquad
j=1,2.
\]

Substituting this transformation into Eqs.~(\ref{eq:CMT1}) and
(\ref{eq:CMT2}) yields
\[
\frac{d\hat c_1}{dz}
=
-i\kappa\hat c_2
\]
\[
\frac{d\hat c_2}{dz}
=
-i\kappa\hat c_1.
\]
Differentiating the first equation once more gives
\[
\frac{d^2\hat c_1}{dz^2}
=
-i\kappa
\frac{d\hat c_2}{dz}
=
-\kappa^2\hat c_1
\]
or equivalently
\[
	\frac{d^2\hat c_1}{dz^2}
	+
	\kappa^2\hat c_1
	=
	0
\]
The same equation is obtained for $\hat c_2(z)$
\[
	\frac{d^2\hat c_2}{dz^2}
	+
	\kappa^2\hat c_2
	=
	0
\]
The solutions are therefore harmonic functions,
\[
\hat c_1(z)
=
A\cos(\kappa z)
+
B\sin(\kappa z)
\]
\[
\hat c_2(z)
=
C\cos(\kappa z)
+
D\sin(\kappa z)
\]
where the constants are determined by the input conditions
\[
\hat c_1(0)=\hat a_1(0),
\qquad
\hat c_2(0)=\hat a_2(0).
\]
From the coupled equations,
\[
\left.
\frac{d\hat c_1}{dz}
\right|_{z=0}
=
-i\kappa\hat a_2(0),
\]
which immediately gives
\[
A=\hat a_1(0),
\qquad
B=-i\hat a_2(0).
\]
Similarly,
\[
C=\hat a_2(0),
\qquad
D=-i\hat a_1(0).
\]
Consequently
\[
	\hat c_1(z)
	=
	\hat a_1(0)\cos(\kappa z)
	-
	i\hat a_2(0)\sin(\kappa z)
\]
\[
	\hat c_2(z)
	=
	\hat a_2(0)\cos(\kappa z)
	-
	i\hat a_1(0)\sin(\kappa z).
\]
Restoring the common propagation phase finally yields
\[
	\hat a_1(z)
	=
	e^{-i\beta z}
	\left[
	\hat a_1(0)\cos(\kappa z)
	-
	i\hat a_2(0)\sin(\kappa z)
	\right]
\]
\[
	\hat a_2(z)
	=
	e^{-i\beta z}
	\left[
	\hat a_2(0)\cos(\kappa z)
	-
	i\hat a_1(0)\sin(\kappa z)
	\right]
\]
Evaluating these expressions at the end of the coupling region,
$z=L_c$, gives the input-output relation of the directional coupler
\[
	\begin{pmatrix}
	\hat b_1\\
	\hat b_2
	\end{pmatrix}
	=
	e^{-i\beta L_c}
	\begin{pmatrix}
	\cos(\kappa L_c)
	&
	-i\sin(\kappa L_c)
	\\
	-i\sin(\kappa L_c)
	&
	\cos(\kappa L_c)
	\end{pmatrix}
	\begin{pmatrix}
	\hat a_1\\
	\hat a_2
	\end{pmatrix}.
\]

The matrix is unitary, as expected for a lossless passive optical device.
The effective transmission and reflection amplitudes are therefore
\(
t=\cos(\kappa L_c),
\qquad
r=-i\sin(\kappa L_c),
\)
which satisfy
\(
|t|^2+|r|^2=1.
\)
The special case
$
\kappa L_c=\frac{\pi}{4}
$
corresponds to a balanced directional coupler
$
|t|=|r|=\frac{1}{\sqrt2},
$
thus reproducing an ideal balanced beam splitter.

\bibliography{nlb}{}

@Article{Gisin2007,
	author={Gisin, Nicolas
	and Thew, Rob},
	title={Quantum communication},
	journal={Nature Photonics},
	year={2007},
	month={Mar},
	day={01},
	volume={1},
	number={3},
	pages={165-171},
	issn={1749-4893},
	doi={10.1038/nphoton.2007.22},
	url={https://doi.org/10.1038/nphoton.2007.22}
}

@article{RevModPhys.74.145,
	title = {Quantum cryptography},
	author = {Gisin, Nicolas and Ribordy, Gr\'egoire and Tittel, Wolfgang and Zbinden, Hugo},
	journal = {Rev. Mod. Phys.},
	volume = {74},
	issue = {1},
	pages = {145--195},
	numpages = {0},
	year = {2002},
	month = {Mar},
	publisher = {American Physical Society},
	doi = {10.1103/RevModPhys.74.145},
	url = {https://link.aps.org/doi/10.1103/RevModPhys.74.145}
}

@Article{Wang2020,
	author={Wang, Jianwei
	and Sciarrino, Fabio
	and Laing, Anthony
	and Thompson, Mark G.},
	title={Integrated photonic quantum technologies},
	journal={Nature Photonics},
	year={2020},
	month={May},
	day={01},
	volume={14},
	number={5},
	pages={273-284},
	issn={1749-4893},
	doi={10.1038/s41566-019-0532-1},
	url={https://doi.org/10.1038/s41566-019-0532-1}
}

@Article{Liu2011,
	author={Liu, Bi-Heng
	and Li, Li
	and Huang, Yun-Feng
	and Li, Chuan-Feng
	and Guo, Guang-Can
	and Laine, Elsi-Mari
	and Breuer, Heinz-Peter
	and Piilo, Jyrki},
	title={Experimental control of the transition from Markovian to non-Markovian dynamics of open quantum systems},
	journal={Nature Physics},
	year={2011},
	month={Dec},
	day={01},
	volume={7},
	number={12},
	pages={931-934},
	issn={1745-2481},
	doi={10.1038/nphys2085},
	url={https://doi.org/10.1038/nphys2085}
}

@Article{Ladd2010,
	author={Ladd, T. D.
	and Jelezko, F.
	and Laflamme, R.
	and Nakamura, Y.
	and Monroe, C.
	and O'Brien, J. L.},
	title={Quantum computers},
	journal={Nature},
	year={2010},
	month={Mar},
	day={01},
	volume={464},
	number={7285},
	pages={45-53},
	issn={1476-4687},
	doi={10.1038/nature08812},
	url={https://doi.org/10.1038/nature08812}
}

@article{Acin2018,
	doi = {10.1088/1367-2630/aad1ea},
	url = {https://doi.org/10.1088/1367-2630/aad1ea},
	year = {2018},
	month = {aug},
	publisher = {IOP Publishing},
	volume = {20},
	number = {8},
	pages = {080201},
	author = {Acín, Antonio and Bloch, Immanuel and Buhrman, Harry and Calarco, Tommaso and Eichler, Christopher and Eisert, Jens and Esteve, Daniel and Gisin, Nicolas and Glaser, Steffen J and Jelezko, Fedor and Kuhr, Stefan and Lewenstein, Maciej and Riedel, Max F and Schmidt, Piet O and Thew, Rob and Wallraff, Andreas and Walmsley, Ian and Wilhelm, Frank K},
	title = {The quantum technologies roadmap: a European community view},
	journal = {New Journal of Physics}
}

@book{Drummond,
	author = {Drummond, Peter and Ficek, Zbigniew},
	year = {2004},
	month = {01},
	pages = {},
	title = {Quantum Squeezing},
	isbn = {978-3-642-08527-7},
	doi = {10.1007/978-3-662-09645-1}
}

@article{Glauber,
	title = {The quantum theory of optical coherence},
	author = {Glauber, Roy J. },
	journal = {Phys. Rev.},
	volume = {130},
	issue = {},
	pages = {2529},
	numpages = {},
	year = {1963},
	month = {June},
	publisher = {American Physical Society},
	doi = {10.1103/PhysRev.130.2529},
	url = {https://doi.org/10.1103/PhysRev.130.2529}
}

@article{Wigner,
	title = {On the Quantum Correction For Thermodynamic Equilibrium},
	author = {Wigner, E. },
	journal = {Phys. Rev.},
	volume = {40},
	issue = {},
	pages = {749},
	numpages = {},
	year = {1932},
	month = {June},
	publisher = {American Physical Society},
	doi = {10.1103/PhysRev.40.749},
	url = {https://doi.org/10.1103/PhysRev.40.749}
}

@Article{Vahala2003,
	author={Vahala, Kerry J.},
	title={Optical microcavities},
	journal={Nature},
	year={2003},
	month={Aug},
	day={01},
	volume={424},
	number={6950},
	pages={839-846},
	issn={1476-4687},
	doi={10.1038/nature01939},
	url={https://doi.org/10.1038/nature01939}
}

@article{RevModPhys.89.035002,
	title = {Quantum sensing},
	author = {Degen, C. L. and Reinhard, F. and Cappellaro, P.},
	journal = {Rev. Mod. Phys.},
	volume = {89},
	issue = {3},
	pages = {035002},
	numpages = {39},
	year = {2017},
	month = {Jul},
	publisher = {American Physical Society},
	doi = {10.1103/RevModPhys.89.035002},
	url = {https://link.aps.org/doi/10.1103/RevModPhys.89.035002}
}

@ARTICLE{1083337,
	author={Chua, L.},
	journal={IEEE Transactions on Circuit Theory}, 
	title={Memristor-The missing circuit element}, 
	year={1971},
	volume={18},
	number={5},
	pages={507-519},
	doi={10.1109/TCT.1971.1083337}}

@article{Chua_2014,
	doi = {10.1088/0268-1242/29/10/104001},
	url = {https://doi.org/10.1088/0268-1242/29/10/104001},
	year = {2014},
	month = {sep},
	publisher = {IOP Publishing},
	volume = {29},
	number = {10},
	pages = {104001},
	author = {Chua, Leon},
	title = {If it’s pinched it’s a memristor},
	journal = {Semiconductor Science and Technology}
}

@article{RevModPhys.84.621,
	title = {Gaussian quantum information},
	author = {Weedbrook, Christian and Pirandola, Stefano and Garc\'{\i}a-Patr\'on, Ra\'ul and Cerf, Nicolas J. and Ralph, Timothy C. and Shapiro, Jeffrey H. and Lloyd, Seth},
	journal = {Rev. Mod. Phys.},
	volume = {84},
	issue = {2},
	pages = {621--669},
	numpages = {0},
	year = {2012},
	month = {May},
	publisher = {American Physical Society},
	doi = {10.1103/RevModPhys.84.621},
	url = {https://link.aps.org/doi/10.1103/RevModPhys.84.621}
}

@article{PhysRevA.52.R2493,
	title = {Scheme for reducing decoherence in quantum computer memory},
	author = {Shor, Peter W.},
	journal = {Phys. Rev. A},
	volume = {52},
	issue = {4},
	pages = {R2493(R)--R2496(R)},
	numpages = {0},
	year = {1995},
	month = {Oct},
	publisher = {American Physical Society},
	doi = {10.1103/PhysRevA.52.R2493},
	url = {https://link.aps.org/doi/10.1103/PhysRevA.52.R2493}
}

@article{PhysRevA.54.1098,
	title = {Good quantum error-correcting codes exist},
	author = {Calderbank, A. R. and Shor, Peter W.},
	journal = {Phys. Rev. A},
	volume = {54},
	issue = {2},
	pages = {1098--1105},
	numpages = {0},
	year = {1996},
	month = {Aug},
	publisher = {American Physical Society},
	doi = {10.1103/PhysRevA.54.1098},
	url = {https://link.aps.org/doi/10.1103/PhysRevA.54.1098}
}

@article{PhysRevLett.129.033602,
	title = {Frequency-Dependent Squeezing from a Detuned Squeezer},
	author = {Junker, Jonas and Wilken, Dennis and Johny, Nived and Steinmeyer, Daniel and Heurs, Mich{\`e}le},
	journal = {Phys. Rev. Lett.},
	volume = {129},
	issue = {3},
	pages = {033602},
	numpages = {6},
	year = {2022},
	month = {Jul},
	publisher = {American Physical Society},
	doi = {10.1103/PhysRevLett.129.033602},
	url = {https://link.aps.org/doi/10.1103/PhysRevLett.129.033602}
}

@article{Solano,
	author = {Sanz, M. and Lamata, L. and Solano, E.},
	title = {Invited Article: Quantum memristors in quantum photonics},
	journal = {APL Photonics},
	volume = {3},
	number = {8},
	pages = {080801},
	year = {2018},
	month = {06},
	issn = {2378-0967},
	doi = {10.1063/1.5036596},
	url = {https://doi.org/10.1063/1.5036596}
}

@article{Hong1987HOM,
	author  = {Hong, C. K. and Ou, Z. Y. and Mandel, L.},
	title   = {Measurement of subpicosecond time intervals
	between two photons by interference},
	journal = {Physical Review Letters},
	volume  = {59},
	number  = {18},
	pages   = {2044--2046},
	year    = {1987},
	doi     = {10.1103/PhysRevLett.59.2044}
}

@article{PhysRevLett.76.722,
	title = {Purification of Noisy Entanglement and Faithful Teleportation via Noisy Channels},
	author = {Bennett, Charles H. and Brassard, Gilles and Popescu, Sandu and Schumacher, Benjamin and Smolin, John A. and Wootters, William K.},
	journal = {Phys. Rev. Lett.},
	volume = {76},
	issue = {5},
	pages = {722--725},
	numpages = {0},
	year = {1996},
	month = {Jan},
	publisher = {American Physical Society},
	doi = {10.1103/PhysRevLett.76.722},
	url = {https://link.aps.org/doi/10.1103/PhysRevLett.76.722}
}

@article{PhysRevA.62.022108,
	title = {Coherent quantum feedback},
	author = {Lloyd, Seth},
	journal = {Phys. Rev. A},
	volume = {62},
	issue = {2},
	pages = {022108},
	numpages = {12},
	year = {2000},
	month = {Jul},
	publisher = {American Physical Society},
	doi = {10.1103/PhysRevA.62.022108},
	url = {https://link.aps.org/doi/10.1103/PhysRevA.62.022108}
}

@book{Wiseman_Milburn_2009, 
	place={Cambridge},
	 title={Quantum Measurement and Control}, 
	 publisher={Cambridge University Press}, 
	 author={Wiseman, Howard M. and Milburn, Gerard J.}, 
	 year={2009}}

@Article{Gough2009,
 	author={Gough, J.
 	and James, M. R.},
 	title={Quantum Feedback Networks: Hamiltonian Formulation},
 	journal={Communications in Mathematical Physics},
 	year={2009},
 	month={May},
 	day={01},
 	volume={287},
 	number={3},
 	pages={1109-1132},
 	issn={1432-0916},
 	doi={10.1007/s00220-008-0698-8},
 	url={https://doi.org/10.1007/s00220-008-0698-8}
 }

@Article{Spagnolo2022,
	author={Spagnolo, Michele
	and Morris, Joshua
	and Piacentini, Simone
	and Antesberger, Michael
	and Massa, Francesco
	and Crespi, Andrea
	and Ceccarelli, Francesco
	and Osellame, Roberto
	and Walther, Philip},
	title={Experimental photonic quantum memristor},
	journal={Nature Photonics},
	year={2022},
	month={Apr},
	day={01},
	volume={16},
	number={4},
	pages={318-323},
	issn={1749-4893},
	doi={10.1038/s41566-022-00973-5},
	url={https://doi.org/10.1038/s41566-022-00973-5}
}

@incollection{WELSCH199963,
	title = {II Homodyne Detection and Quantum-State Reconstruction},
	editor = {E. Wolf},
	series = {Progress in Optics},
	publisher = {Elsevier},
	volume = {39},
	pages = {63-211},
	year = {1999},
	issn = {0079-6638},
	doi = {https://doi.org/10.1016/S0079-6638(08)70389-5},
	url = {https://www.sciencedirect.com/science/article/pii/S0079663808703895},
	author = {Dirk-Gunnar Welsch and Werner Vogel and Tomáš Opatrný}
}

@article{PhysRevA.106.013518,
  title = {Variational quantum algorithm for Gaussian discrete solitons and their boson sampling},
  author = {Conti, Claudio},
  journal = {Phys. Rev. A},
  volume = {106},
  issue = {1},
  pages = {013518},
  numpages = {18},
  year = {2022},
  month = {Jul},
  publisher = {American Physical Society},
  doi = {10.1103/PhysRevA.106.013518},
  url = {https://link.aps.org/doi/10.1103/PhysRevA.106.013518}
}

@article{Gilmore1974,
  author  = {Robert Gilmore},
  title   = {Baker--Campbell--Hausdorff formulas},
  journal = {Journal of Mathematical Physics},
  volume  = {15},
  number  = {12},
  pages   = {2090--2092},
  year    = {1974},
  doi     = {10.1063/1.1666587}
}

@book{SakuraiNapolitano2017,
  author    = {J. J. Sakurai and Jim Napolitano},
  title     = {Modern Quantum Mechanics},
  edition   = {2nd},
  publisher = {Cambridge University Press},
  year      = {2017}
}

@book{NielsenChuang2010,
  author    = {Michael A. Nielsen and Isaac L. Chuang},
  title     = {Quantum Computation and Quantum Information},
  edition   = {10th Anniversary},
  publisher = {Cambridge University Press},
  year      = {2010}
}

\end{document}